\documentclass[pdflatex,sn-nature]{sn-jnl}
\usepackage[utf8]{inputenc}
\usepackage{graphicx}
\usepackage{etoolbox}
\makeatletter
\patchcmd{\@maketitle}{\vskip21pt}{\vskip3pt}{}{}
\patchcmd{\@maketitle}{\removelastskip\vskip36pt}{\removelastskip\vskip14pt}{}{}
\makeatother
\usepackage{amsmath,amssymb}
\usepackage{booktabs}
\usepackage{lineno}
\usepackage{multirow}
\usepackage{makecell}
\usepackage{array}
\usepackage{rotating}
\usepackage{colortbl}
\usepackage{xcolor}
\usepackage{placeins}

\AtBeginDocument{
  \setlength{\abovedisplayskip}{6pt plus 2pt minus 2pt}
  \setlength{\belowdisplayskip}{6pt plus 2pt minus 2pt}
  \setlength{\abovedisplayshortskip}{3pt plus 1pt}
  \setlength{\belowdisplayshortskip}{4pt plus 1pt minus 1pt}
}
\renewcommand{\figurename}{Fig.}
\renewcommand{\figurecaptionfont}{\normalfont\fontsize{9}{10.6}\selectfont}
\newif\ifmainplate
\newsavebox{\sclegend}
\newlength{\scimageheight}
\makeatletter
\newcommand{\scplate}[5][0pt]{%
  \begin{minipage}{\linewidth}%
    \def\@captype{figure}%
    \phantomsection\let\scplatehref\@currentHref
    \setbox\sclegend=\vbox{\hsize=\linewidth
      \caption[]{\textbf{#4}\space #5}\let\@currentHref\scplatehref\label{#2}}%
    \setlength{\scimageheight}{\dimexpr\textheight-\ht\sclegend-\dp\sclegend-12pt-#1\relax}%
    \centerline{\ifmainplate\includegraphics[width=429.46bp,keepaspectratio]{#3}\else\includegraphics[width=\linewidth,height=\scimageheight,keepaspectratio]{#3}\fi}%
    \ifmainplate\vspace{7pt}\fi\nointerlineskip\box\sclegend
  \end{minipage}}
\makeatother

\hypersetup{bookmarksdepth=3,hidelinks,breaklinks=true,pdftitle={Predicting branch-specific gene expression from single-cell snapshots with hierarchical flow matching},pdfauthor={Xichen Yan, Mengran Li, Bingo Wing-Kuen Ling, Fuji Yang, Stan Z. Li, Zelin Zang}}
\newcolumntype{C}[1]{>{\centering\arraybackslash}p{#1}}
\definecolor{dcyan}{RGB}{0,139,139}
\unnumbered
\newcommand{\platebookmark}[1]{%
  \ifcase\value{figure}\pdfbookmark[2]{Fig. 1. SCLineage overview}{plate1}%
  \or\pdfbookmark[2]{Fig. 2. Cell states and developmental order}{plate2}%
  \or\pdfbookmark[2]{Fig. 3. Branching and shared ancestry}{plate3}%
  \or\pdfbookmark[2]{Fig. 4. Barcode-linked fate inference}{plate4}%
  \or\pdfbookmark[2]{Fig. 5. Held-out prediction in LARRY}{plate5}%
  \or\pdfbookmark[2]{Fig. 6. Path requests and tissue comparisons}{plate6}\fi}
\newcommand{\plateoffset}{\ifnum\value{figure}<2\vspace*{44pt}\else\vspace*{10pt}\fi\nointerlineskip}
\newcommand{\mainfigure}[4]{%
  \begin{figure}[p]\mainplatetrue
  \renewcommand{\figurecaptionfont}{\normalfont\fontsize{9.1}{11.15}\selectfont}%
  \centering\begin{minipage}[c][\textheight][t]{\linewidth}\centering\plateoffset\platebookmark{#1}\scplate{#1}{#2}{#3}{#4}\end{minipage}%
  \end{figure}%
}
\makeatletter
\patchcmd{\@maketitle}{\vskip20pt}{\vskip6pt}{}{}
\patchcmd{\@maketitle}{\vskip20pt}{\vskip11pt}{}{}
\patchcmd{\@maketitle}{\vskip24pt}{\vskip11pt}{}{}
\patchcmd{\@maketitle}{\vskip24pt}{\vskip11pt}{}{}
\makeatother
\makeatletter
\patchcmd{\@maketitle}{\removelastskip\vskip14pt\vskip0pt}{\removelastskip\vskip5pt\vskip0pt}{}{}
\makeatother
\appto\Titlefont{\centering}
\begin{document}
\title{Predicting branch-specific gene expression\\from single-cell snapshots with hierarchical flow matching}
\author[1,2]{\fnm{Xichen} \sur{Yan}}
\author[3]{\fnm{Mengran} \sur{Li}}
\author[2]{\fnm{Bingo Wing-Kuen} \sur{Ling}}
\author[2]{\fnm{Fuji} \sur{Yang}}
\author[4]{\fnm{Stan Z.} \sur{Li}}
\author*[2]{\fnm{Zelin} \sur{Zang}}
\email{\href{mailto:zlzang@tias.ac.cn}{zlzang@tias.ac.cn}}

\affil[1]{\orgname{Zhejiang University}, \orgaddress{\city{Hangzhou}, \country{China}}}
\affil[2]{\orgname{Tsientang Institute for Advanced Study}, \orgaddress{\city{Hangzhou}, \country{China}}}
\affil[3]{\orgname{Sun Yat-sen University}, \orgaddress{\country{China}}}
\affil[4]{\orgname{Westlake University}, \orgaddress{\city{Hangzhou}, \country{China}}}
\abstract{Related lineages share transcriptional programmes before they diverge. Single-cell RNA sequencing samples different cells at each stage, making it difficult to predict how gene expression in the same progenitor might change along alternative branches. Here we present SCLineage, a flow-matching model that learns a hierarchy of transcriptional states from single-cell snapshots and predicts expression along a chosen branch at a specified time. In mouse haematopoiesis, SCLineage covered more observed day-6 states when conditioned on the full path than on the terminal node alone. A larger fraction of predictions also fell near observed cells. Predicted fate proportions reflected differences among barcoded clones. Specifying a neutrophil or monocyte path shifted predictions towards that branch even when it was absent from the starting cell's eligible training matches. When refitted to mouse pancreatic data, SCLineage also covered more observed states at a withheld stage than TIGON or scDiffEq.
}
\maketitle
\section*{Introduction}\phantomsection\addcontentsline{toc}{section}{Introduction}
\begingroup\linespread{0.945}\selectfont
\ifdefined\allMainLegends\else\linespread{1.06}\selectfont\setlength{\parskip}{2pt}\fi
A haematopoietic progenitor can give rise to both neutrophils and monocytes~\mbox{\cite{waddington1957strategy,orkin2008hematopoiesis,paul2015myeloid}}. How would its gene expression differ at the same later time along these two branches? Single-cell RNA sequencing (scRNA-seq) captures successive stages of differentiation, but the measurement destroys each cell~\mbox{\cite{klein2015droplet,macosko2015highly,weinreb2018limits}}. Lineage tracing links early cells to their clonal relatives~\mbox{\cite{weinreb2020lineage,alemany2018scartrace,sashittal2025inferring,wang2022cospar}}, leaving the alternative outcomes of an individual progenitor unobserved.

Trajectory inference reconstructs developmental branches from single-cell profiles~\mbox{\cite{trapnell2014monocle,street2018slingshot,wolf2019paga,rizvi2017single,haghverdi2016dpt,saelens2019benchmark}}. Transcriptomic velocity~\cite{wang2024phylovelo} and optimal transport~\mbox{\cite{klein2025moscot,schiebinger2019wot,tong2020trajectorynet,forrow2021lineageot}} relate cell states across time. Other methods order changes in gene expression~\cite{qu2025gene} or estimate the probability of reaching each fate~\mbox{\cite{setty2019palantir,lange2022cellrank,weiler2024cellrank2}}. To compare alternative outcomes for the same cell, we also need to specify which branch a prediction should follow. TIGON infers cell velocities and population growth~\cite{sha2024tigon}, and scDiffEq simulates stochastic trajectories~\cite{vinyard2025scdiffeq}. In the configurations evaluated here, neither takes a branch as input. Conditional generative models~\mbox{\cite{lopez2018deep,lotfollahi2019scgen,klein2025cellflow,palma2025cfgen}} allow us to vary that input while holding the starting cell and target time fixed.

A terminal label identifies a branch but leaves the model to infer which features it shares with other branches. In dimensionality reduction, \mbox{DMT-ME} routes related observations through shared model components~\cite{zang2026dmtme}. For single-cell data, HDTree uses paths through a hierarchy of transcriptional states to generate cells from noise~\cite{zang2026hdtree}. Each leaf uniquely identifies its path in a fixed tree. Encoding the path level by level also lets related branches share embeddings up to the point where they diverge.

\begingroup\linespread{0.945}\selectfont
\mainfigure{fig:concept}{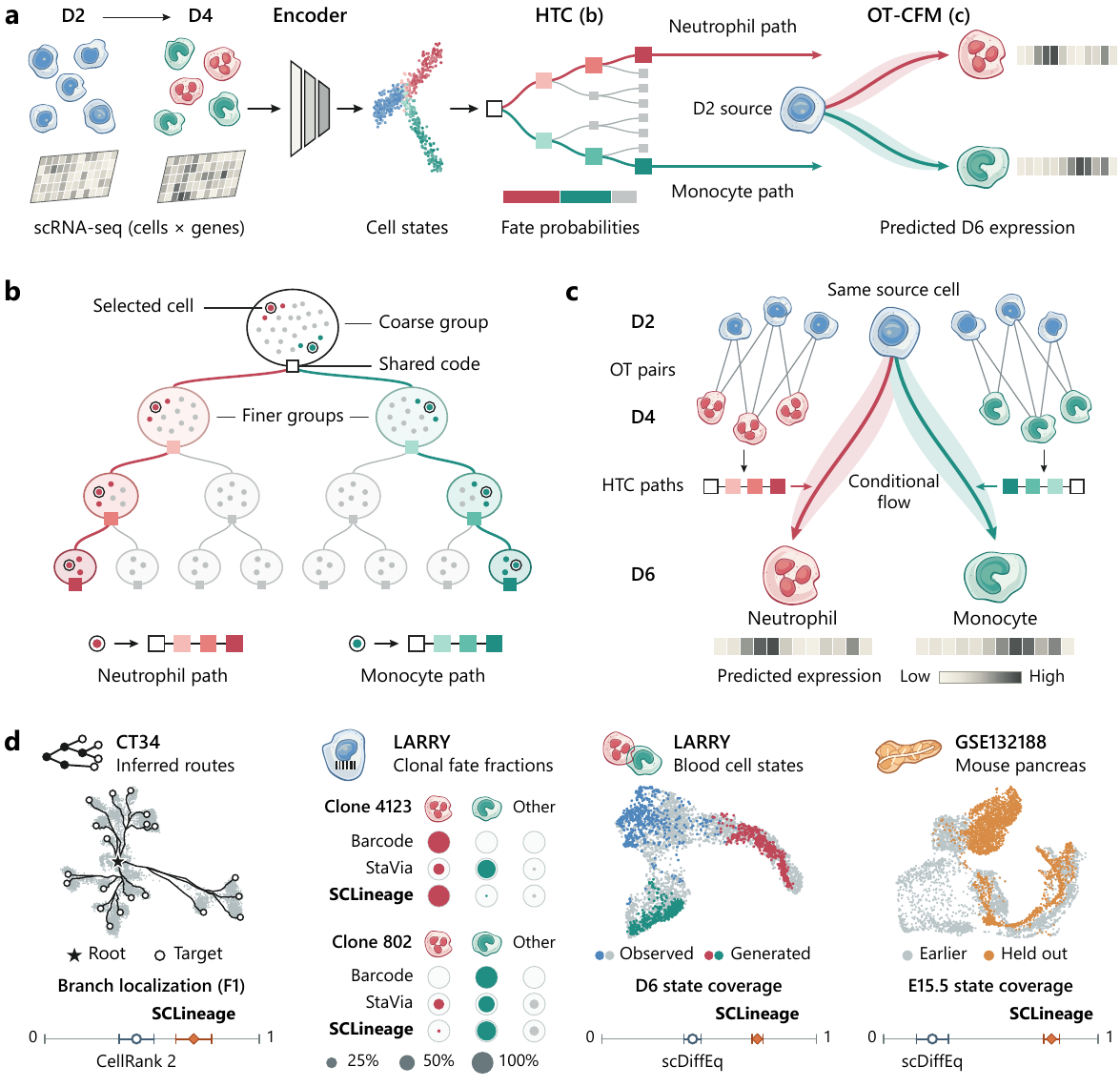}
{SCLineage uses hierarchical paths to predict branch-specific expression.}
{\textbf{a,} An encoder maps single-cell RNA profiles to continuous states. The hierarchical tree codebook (HTC) assigns each cell a path. In LARRY, fate inference uses all sampled days and annotated mature cells. The bar illustrates probabilities for neutrophils (red), monocytes (teal) and other fates (grey). A separate model predicts day 6 (D6) expression from D2 and D4 data. Blue marks D2 cells.
\textbf{b,} Rings mark the same two cells at four of the eight levels of the hierarchy. The cells share a code at a coarse resolution (open square) and follow different branches at finer resolutions. Each cell selects the nearest eligible child at each level.
\textbf{c,} Thin lines show optimal transport matches between D2 and D4 cells. In optimal-transport-coupled conditional flow matching (OT-CFM), the matched D4 cell's path conditions the velocity field during training. Changing the path while holding the starting cell, initial noise and target day fixed yields alternative D6 profiles (Fig.~\ref{fig:path_interventions}a--d). Panels \textbf{a--c} are schematic. Expression strips in \textbf{a} and \textbf{c} share the same gene order.
\textbf{d,} Black lines trace inferred CT34 routes (Fig.~\ref{fig:lineage_structure}a). For two retrospectively selected LARRY clones, dot area shows fate fractions observed in barcode-linked D6 descendants or inferred from D2 cells (Fig.~\ref{fig:clonal_validation}b,c). A full circle represents 100\%. The blood map shows D2 (blue) and later observations (grey) alongside D6 predictions (red and teal, Fig.~\ref{fig:route_generation}b). The pancreatic map shows earlier (grey) and held-out E15.5 (orange) observations. Diamonds mark SCLineage means and open circles the highest competing means. Whiskers show one sample standard deviation on either side. Branch localization (F1) summarizes five CT34 fits (Fig.~\ref{fig:lineage_structure}b). State coverage (kNN recall) summarizes three resampling repetitions for LARRY (Fig.~\ref{fig:route_generation}f) and three model seeds for mouse pancreas (Fig.~\ref{fig:path_interventions}g and Supplementary Fig.~\ref{fig:supp_generation_extensions}b). Individual trajectories remain unobserved.}
\endgroup

Here we introduce SCLineage, which uses flow matching~\cite{tong2024otcfm} to predict how expression in an observed cell might change along a chosen branch (Fig.~\ref{fig:concept}a--c). We tested whether the inferred paths recovered known branches in simulations and distinguished clones with different fates in mouse haematopoiesis~\cite{weinreb2020lineage}. We then compared full paths with terminal labels for predicting later blood cell states and tested prediction at a withheld stage in mouse pancreas~\cite{bastidasponce2019pancreas} (Fig.~\ref{fig:concept}d).
\par\endgroup
\ifdefined\allMainLegends\else\clearpage\fi
\section*{Results}\phantomsection\addcontentsline{toc}{section}{Results}
\begingroup
\setlength{\emergencystretch}{1.5em}
\ifdefined\allMainLegends\else\linespread{1.055}\selectfont\setlength{\parskip}{2pt}\fi

\subsection*{SCLineage predicts expression along alternative branches from the same cell}

SCLineage maps RNA profiles to a continuous space and holds this map fixed while fitting a hierarchical tree codebook (HTC). The codebook assigns each cell to successively finer groups. A path through these groups describes the cell's transcriptional state at several resolutions. Sampling days supply the time information (Fig.~\ref{fig:concept}a,b).

We used these paths in two ways in mouse haematopoiesis~\cite{weinreb2020lineage}. To infer fate probabilities, we used RNA from days 2, 4 and 6 to identify groups that early cells shared with annotated mature cells. To predict future expression, we withheld day~6 and matched day-2 and day-4 cells by expression similarity and the levels their paths shared. We used each matched day-4 path to condition a velocity field learned by flow matching~\cite{tong2024otcfm}. Integrating the field from the same day-2 cell along different paths gave alternative predictions for day~6 (Fig.~\ref{fig:concept}a--d).

\subsection*{The cell map preserves developmental order within branching lineages}

We first asked whether the cell map preserved developmental order within a branch. In the CT34 simulation, successive binary and ternary splits produce lineages of unequal abundance. Colouring the same map by reference state and by developmental time revealed distinct branches with a gradual progression from early to late cells along each one (Fig.~\ref{fig_benchmark}a and Supplementary Section~\hyperref[app:S1.1]{S1.1}).

\begingroup\linespread{0.975}\selectfont
\mainfigure{fig_benchmark}{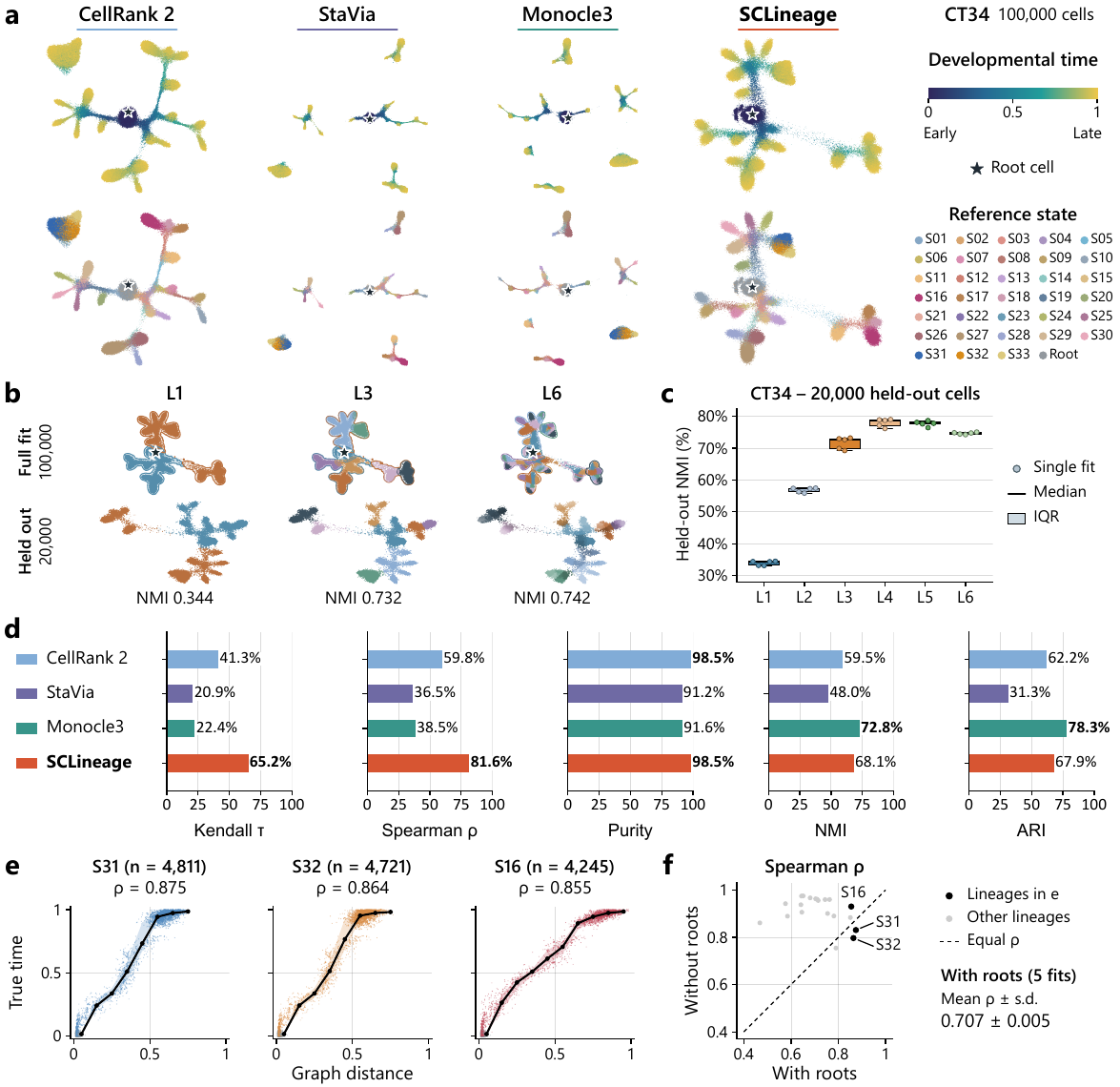}
{Cell-state organization and developmental ordering in CT34.}
{\textbf{a,} 100,000 CT34 cells coloured by normalized developmental time (top) or reference state (bottom, 34 states, Supplementary Fig.~\ref{fig:supp_htc_scaffold}b). Stars mark the same root cell as in \textbf{b}.
\textbf{b,} HTC levels 1, 3 and 6. In the full fit (100,000 cells), contours show cell density and stars mark the root cell. Colours denote groups within each fit and recur across parents at level 6 in the full fit. The lower maps show 20,000 cells withheld during training on the other 80,000 cells. We chose the embedding from seed 44 for display because its aspect ratio made the groups easier to see.
\textbf{c,} NMI measures agreement with reference states. Points show held-out NMI for five fits (seeds 42--46). Boxes span the interquartile range (IQR), lines mark medians and whiskers extend to the most extreme observations within 1.5 IQRs of each box. Supplementary Figs.~\ref{fig:supp_htc_scaffold}a and \ref{fig:supp_ct34_benchmarks}a give the HTC tree and per-level means and sample standard deviations, respectively.
\textbf{d,} In a separate 10,000-cell analysis, Kendall $\tau$ and Spearman $\rho$ measure temporal ordering, purity measures local homogeneity, and NMI and ARI measure agreement with reference states. Bars show three-record means as percentages. Bold marks the top displayed values, including ties. Error bars are omitted. Sample standard deviations are in the source data (Supplementary Section \hyperref[app:S2.1]{S2.1}).
\textbf{e,} Graph distance versus true developmental time. We computed distances on the frozen representation-based neighbour graph independently of HTC routing. The three examples (seed 45) were selected retrospectively for high Spearman correlations across 20 lineages and five fits. Each includes the same 2,009 root cells. Lines and bands show medians and IQRs within fixed distance bins.
\textbf{f,} Black points mark the three examples among 20 lineages compared with and without root cells (seed 45). With root cells, the mean across lineages was $0.707 \pm 0.005$ over five technical fits (mean $\pm$ sample s.d.).}
\endgroup

We quantified this progression on the cell-neighbour graph independently of the hierarchical assignments. Across the 20 lineages, cells farther from the root generally occurred later in development (Fig.~\ref{fig_benchmark}e,f). In a separate descriptive comparison, cell order agreed most closely with developmental time for SCLineage, whereas clusters agreed most closely with reference states for Monocle3~\cite{cao2019monocle3} (Fig.~\ref{fig_benchmark}d and Supplementary Section~\hyperref[app:S2.1]{S2.1}).

The hierarchy first separated broad groups and then resolved finer states within each group. In cells withheld during fitting, agreement with reference states peaked at the fourth level and declined as groups split further. At this resolution, the HTC recovered reference states more accurately than k-means with the same number of groups on the same cell map (Fig.~\ref{fig_benchmark}b,c and Supplementary~Figs.~\ref{fig:updated_htc}a,b and \ref{fig:supp_ct34_benchmarks}a).

\subsection*{SCLineage recovers shared ancestry across successive branch points}

The order of cells along a lineage does not by itself establish which branches share an ancestor. In one region of the CT34 tree, the routes to S09 and S10 pass through S04, S06 and S08 before they diverge. SCLineage recovered the entire shared sequence and both subsequent transitions. The routes inferred by CellRank~2~\cite{weiler2024cellrank2} included transitions absent from the reference tree (Fig.~\ref{fig:lineage_structure}a). SCLineage also recovered the complete sequences in a second region. We selected both regions after fitting to illustrate how the inferred routes compared with the reference (Supplementary~Figs.~\ref{fig:supp_fig3_routes_ancestry}a and \ref{fig:supp_ct34_benchmarks}d).

\begingroup\linespread{0.975}\selectfont
\mainfigure{fig:lineage_structure}{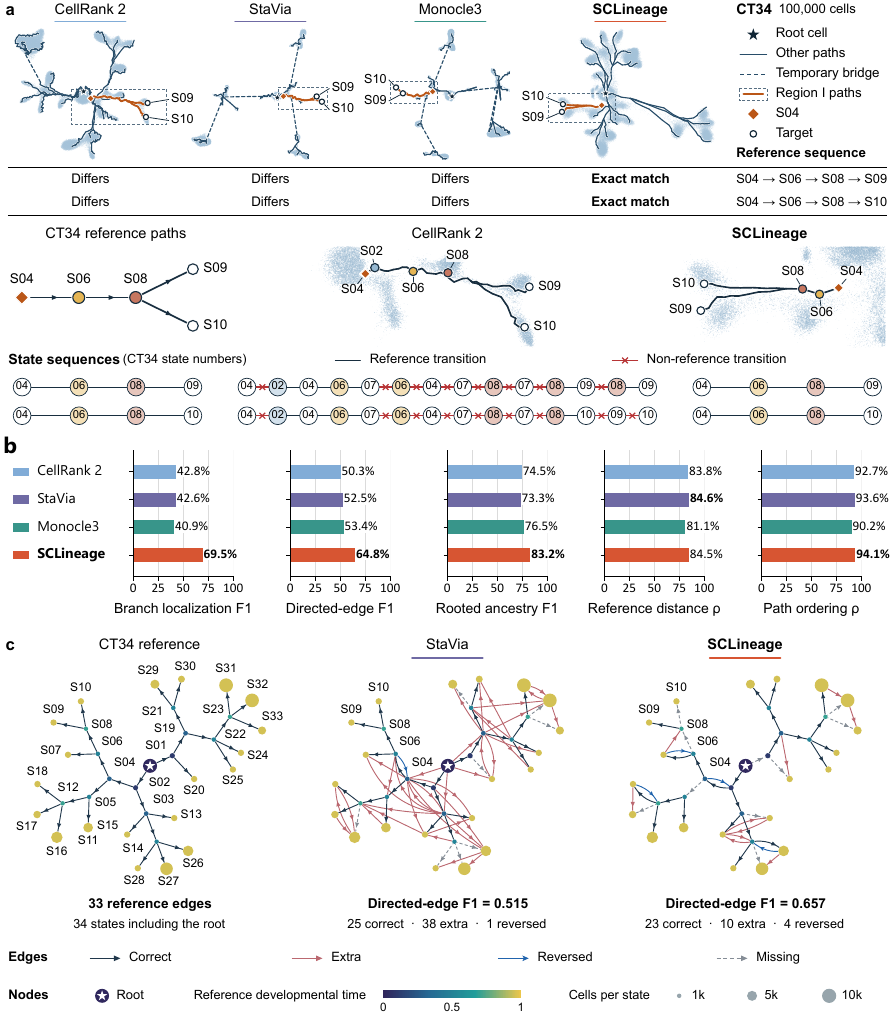}
{SCLineage recovers branching and shared ancestry in CT34.}
{\textbf{a,} Each map shows 20 inferred routes through the same 100,000 cells (seed 43). Stars mark the root, dashed lines indicate temporary bridges and boxes mark region I, selected retrospectively. For each path from S04 (diamond) to S09 or S10 (open circles), we compared the complete state sequence with the reference from the first visit to S04, collapsing consecutive repeats. Enlargements show 16,000 background cells and the full routes. Coloured circles mark first visits to S02, S06 and S08. The numbered nodes below give the sequences. Crosses mark transitions absent from the directed reference graph. We show CellRank 2 in detail because its routes traversed the most distinct non-reference cell edges in this region. Supplementary Figs.~\ref{fig:supp_fig3_routes_ancestry}a and \ref{fig:supp_ct34_benchmarks}d cover both selected regions.
\enspace\textbf{b,} Bars show mean F1 scores and Spearman correlations ($\rho$) as percentages across five fits (seeds 44--48) on 60 fixed root-to-terminal queries. Path ordering measures agreement with developmental time along graph routes. Bold values mark the highest unrounded mean. Supplementary Fig.~\ref{fig:supp_ct34_benchmarks}b,c reports sample standard deviations.
\enspace\textbf{c,} Reference and inferred graphs for the same 60 queries (seed 44). Nodes share coordinates across graphs. Area denotes cell count, colour denotes median reference developmental time and a star marks the root. Labels identify the states highlighted in \textbf{a}. Solid arrows mark correct, extra or reversed predictions. Dashed arrows mark missing edges.}
\endgroup

Across the tree, SCLineage had the highest mean F1 scores for locating branch points, recovering directed edges and identifying ancestor--descendant relationships. Cell order along the inferred routes also agreed most closely with developmental time (Fig.~\ref{fig:lineage_structure}b and Supplementary~Fig.~\ref{fig:supp_ct34_benchmarks}b,c). In the fit shown in Fig.~\ref{fig:lineage_structure}c, StaVia~\cite{stassen2024stavia} recovered slightly more reference edges but also introduced more connections that were absent or reversed in the reference.

For nearly all pairs of terminal states, the inferred and reference trees assigned the same set of descendants to the last common ancestor. The remaining differences arose where the inferred tree divided a reference group into smaller, compatible subgroups (Supplementary~Fig.~\ref{fig:supp_fig3_routes_ancestry}b).

\ifdefined\allMainLegends\else\clearpage\fi
\subsection*{Early RNA profiles distinguish clones with different fate biases}

In the LARRY mouse haematopoiesis dataset~\cite{weinreb2020lineage}, lineage barcodes let us test whether early RNA profiles distinguished clones with different outcomes. We fitted each representation to RNA from all three days, including the test clones. For each test clone, we compared the fates inferred from early profiles with the proportions of mature cell types among its barcoded day-6 descendants (Fig.~\ref{fig:clonal_validation}a and Supplementary Table~\ref{tab:information_isolation}).

\begingroup\linespread{0.975}\selectfont
\mainfigure{fig:clonal_validation}{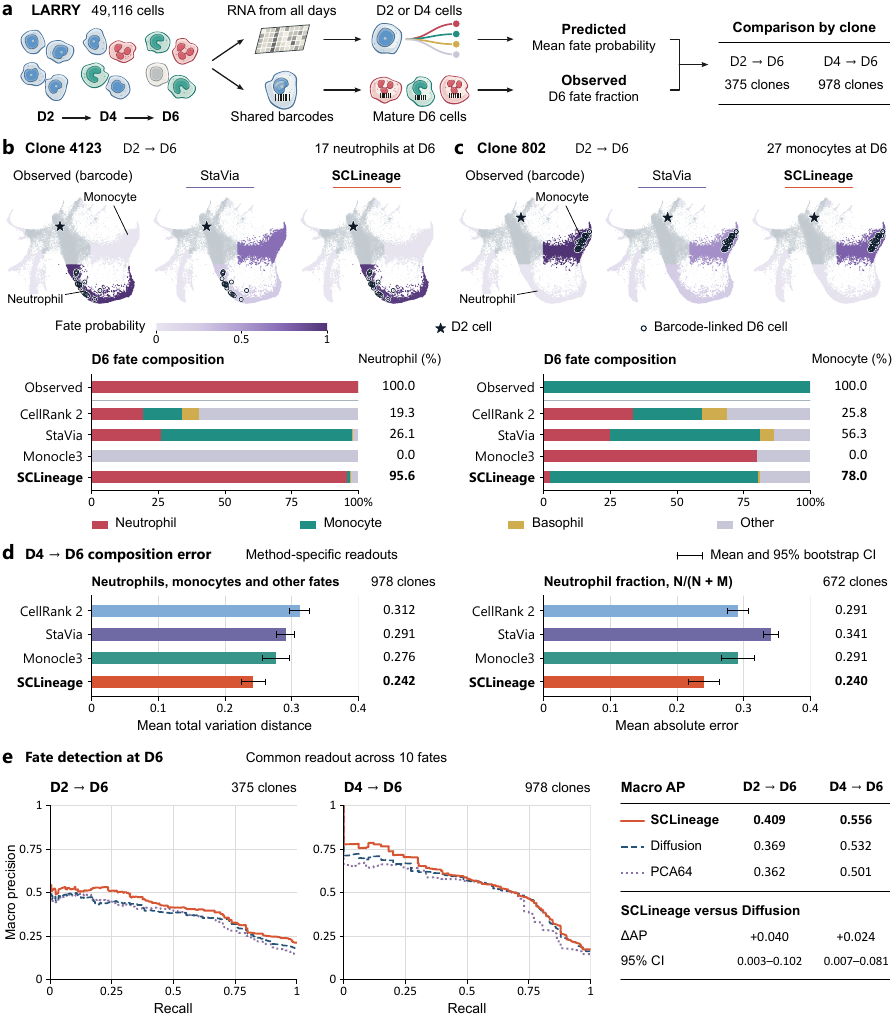}
{Fate proportions inferred from early RNA profiles agree with those of barcode-linked descendants.}
{\textbf{a,} We learned representations from RNA profiles of all 49,116 LARRY cells, excluding barcodes, sampling days and cell labels from this step. Sampling days and mature D6 annotations subsequently informed fate inference. We assigned 30\% of clone groups to development and 70\% to testing. For each test clone with at least one cell on the source day and at least three mature D6 descendants, we compared mean inferred probabilities across source cells with observed D6 fate fractions.
\enspace \textbf{b,c,} All mature D6 descendants in two retrospectively selected clones were neutrophils (4123) or monocytes (802). Stars mark D2 cells and open circles mark barcode-linked D6 descendants on the original SPRING map~\cite{weinreb2018spring}. Purple shows observed fractions or inferred probabilities for each clone, projected onto mature cell populations. Bars show D6 compositions. Other includes seven additional fates and any unassigned probability. Numbers give the indicated fate's percentage.
\enspace \textbf{d,} Bars show mean errors for each method's own readout. Total variation distance uses three groups, pooling basophils with other fates. We measured the absolute error in the neutrophil fraction among neutrophils (N) and monocytes (M) for clones evaluable by all methods. Whiskers show percentile 95\% confidence intervals (CIs) from 20,000 paired clone bootstrap resamples.
\enspace \textbf{e,} We evaluated a common day-ordered readout. A fate was present if any mature D6 descendant had that annotation. Curves show mean precision across ten fates at each recall level. Macro AP is the mean of the ten fate-specific average precision scores. $\Delta$AP is SCLineage minus Diffusion. Paired percentile CIs used 619 and 634 valid clone-group resamples out of 1,000 for D2 and D4, respectively. Estimates remained fixed during resampling in \textbf{d,e}.}
\endgroup

Two clones illustrate how early these differences were apparent. All mature descendants observed on day~6 were neutrophils in clone~4123 and monocytes in clone~802. From day-2 profiles, SCLineage assigned the highest probability to the corresponding fate in each case (Fig.~\ref{fig:clonal_validation}b,c). We chose both examples after examining the clonal outcomes.

Across test clones, SCLineage gave the lowest mean error in estimating the proportions of neutrophils, monocytes and other fates from day-4 profiles. It also most accurately estimated the balance between neutrophils and monocytes in clones evaluable by all methods (Fig.~\ref{fig:clonal_validation}d and Supplementary~Figs.~\ref{fig:supp_fig4_paired} and \ref{fig:supp_clonal_benchmarks}a). When we applied the same fate estimation rule to all representations, SCLineage had the highest macro-average precision across ten mature fates on both source days (Fig.~\ref{fig:clonal_validation}e and Supplementary~Fig.~\ref{fig:supp_clonal_benchmarks}b).

\subsection*{Predictions recover cell states and differences in clonal fate proportions}

The fate estimates above used RNA from all three days. To test prediction at an unobserved stage, we withheld each LARRY sampling day in turn and evaluated interpolation, forward prediction and backward reconstruction. In the forward task, we started from the same day-2 cells and specified either a neutrophil or a monocyte path. The predicted profiles overlapped the corresponding day-6 populations (Fig.~\ref{fig:route_generation}a,b).

\begingroup\linespread{0.975}\selectfont
\mainfigure{fig:route_generation}{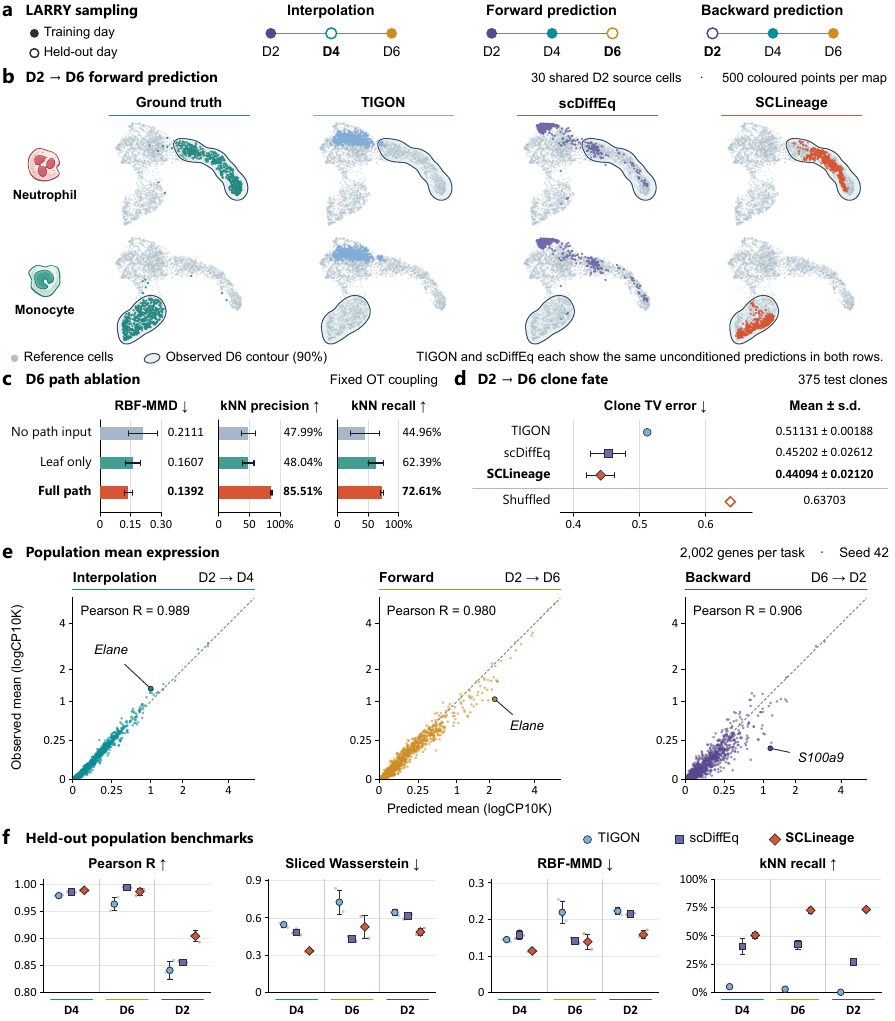}
{Recovery of cell states and clonal fate composition at held-out stages in LARRY.}
{\textbf{a,} Each task uses two training days and one held-out day.
\enspace\textbf{b,} Forward prediction from 30 shared D2 cells (seed 42). Each row shows 500 observed D6 cells of one lineage and 500 predictions per method on the same UMAP of 2,949 observed cells (grey). Outlines enclose 90\% of the estimated density of the observed D6 lineage. The two rows reuse the same unconditioned predictions for each of TIGON and scDiffEq. SCLineage received a separate path request for each row.
\enspace\textbf{c,} D6 prediction with the same hierarchy-aware optimal transport (OT) coupling and three velocity-network inputs (no path, labelled ``No path input'', the HTC leaf alone or the full path). The full-path nearest-neighbour estimates also appear in Supplementary Fig.~\ref{fig:updated_quality}.
\enspace\textbf{d,} Mean total variation (TV) distance between predicted and barcode-linked D6 fate proportions for 375 equally weighted clones (530 D2 cells, 32 predictions per cell per seed). A common classifier fitted on 172 development clones estimated neutrophil, monocyte and other fate proportions. The open diamond gives the mean over 1,000 permutations of complete prediction vectors among clones per seed, without fixed points.
\enspace\textbf{e,} Population means for 2,002 genes per task (seed 42). Pearson $R$ uses mean logCP10K values before square-root axis spacing. Dashes mark equality. Labels identify the largest absolute errors.
\enspace\textbf{f,} For each task, all three methods drew source cells from the same day. TIGON and scDiffEq used identical source cells, whereas SCLineage sampled source cells from its training-day coupling. In \textbf{c,d,f}, bars or filled symbols show means and whiskers show sample standard deviations across three model seeds (42--44) or, for $k$-nearest-neighbour (kNN) metrics, three repetitions of five resamples of 500 cells per population. Small dots in the first three plots of \textbf{f} mark individual fits. Arrows indicate the favourable direction.}
\endgroup

Across all three tasks, SCLineage covered more observed states than TIGON~\cite{sha2024tigon} or scDiffEq~\cite{vinyard2025scdiffeq}. For day~6, scDiffEq gave the highest correlation in mean gene expression and the lowest sliced Wasserstein distance (Fig.~\ref{fig:route_generation}e,f and Supplementary~Fig.~\ref{fig:supp_generation_benchmarks}). SCLineage more closely reproduced cell-type proportions and the distributions of haematopoietic programme scores (Supplementary~Figs.~\ref{fig:updated_quality} and \ref{fig:updated_biology}). We also fitted each method separately to mouse pancreatic cells from E13.5 and E14.5~\cite{bastidasponce2019pancreas}. At E15.5, SCLineage covered more observed states than either comparator and had the smallest distributional discrepancy by mean RBF-MMD (Fig.~\ref{fig:path_interventions}g and Supplementary~Fig.~\ref{fig:supp_generation_extensions}b).

To test how the path input affected day-6 predictions in blood, we held the optimal transport coupling fixed and varied the input to the velocity network. Adding the leaf code alone increased coverage (recall) with little change in the fraction of predictions near observed cells (precision). In this comparison, the full path increased both measures and reduced the discrepancy between predicted and observed distributions (Fig.~\ref{fig:route_generation}c and Supplementary~Fig.~\ref{fig:supp_path_ablation}).

We then sampled paths for each day-2 cell and compared predicted fate proportions with the observed proportions in its clone. SCLineage had the lowest mean error, closely followed by scDiffEq. Shuffling predictions among clones preserved the overall fate proportions but weakened agreement with each clone's own descendants (Fig.~\ref{fig:route_generation}d and Supplementary~Fig.~\ref{fig:supp_generation_extensions}a).

\subsection*{A specified path redirects predictions beyond a cell's training matches}

The agreement with clonal outcomes could reflect which paths were available to each cell during sampling. To test whether the fitted velocity field could follow a different path, we selected day-2 cells whose eligible day-4 matches included only one of the two branches. We compared predictions along a sampled path and a specified path to the other branch, holding the model, starting cell, initial noise and target day fixed (Fig.~\ref{fig:path_interventions}a,b).

\begingroup\linespread{0.975}\selectfont
\mainfigure{fig:path_interventions}{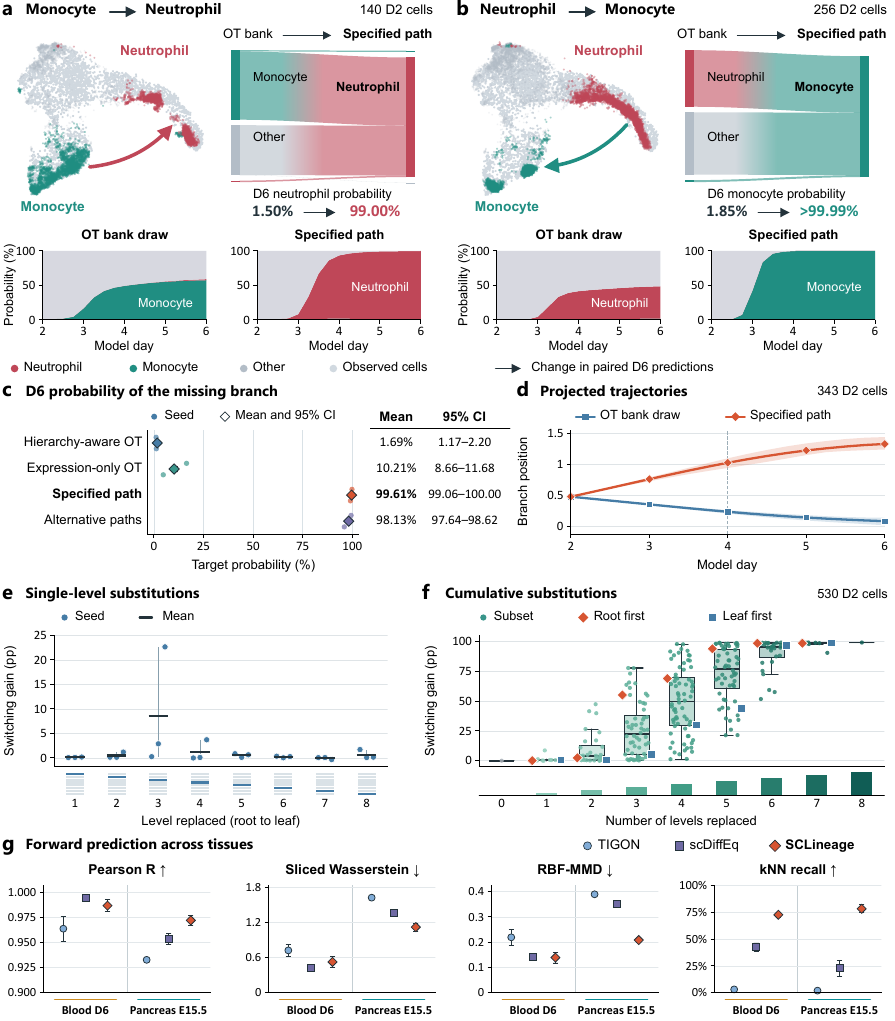}
{Branch-specific predictions for the same starting cells and forward prediction in two tissues.}
{\textbf{a,b,} Paired D6 predictions for neutrophil (\textbf{a}) and monocyte (\textbf{b}) requests. Each map overlays predictions from both conditions on the observed-cell UMAP of Fig.~\ref{fig:route_generation}b. Arrows indicate the requested change of branch. Ribbons link the most probable classes for the same source and noise draw under OT sampling (left) and a specified path (right). Widths give fractions of paired draws, with equal weight per fit. Numbers below the ribbons give mean D6 target probabilities. Stacked areas show mean class probabilities at 17 model times. Of 343 distinct sources, 53 contributed to both directions across fits. The maps and time courses follow the display conventions of scDiffEq~\cite{vinyard2025scdiffeq}.
\enspace\textbf{c,} Mean probability assigned by the classifier to the requested branch at D6. For each D2 cell, that branch was absent from its eligible D4 matches. Circles mark individual fits. Diamonds and whiskers give means and 95\% paired clone-bootstrap confidence intervals (2,000 resamples). Alternative paths lead to the same requested branch.
\enspace\textbf{d,} Position along the axis between the D4 centroids of the represented (0) and requested (1) branches. Lines and shading show the mean and range across three fits.
\enspace\textbf{e,f,} Change in the paired branch score towards the requested fate, in percentage points (pp), for 530 sources. In \textbf{e}, circles and horizontal marks show individual fits and means (32 paired draws per source). In \textbf{f}, each dot represents a subset of levels, averaged over both directions and three fits (first four draws per source). Orange diamonds and blue squares mark substitutions starting at the root and leaf, respectively. Boxes show quartiles and medians, with whiskers extending to the furthest values within 1.5 interquartile ranges. The strips identify the level or number of levels replaced.
\enspace\textbf{g,} Forward prediction after separate training in blood and pancreas. Symbols and whiskers show means and sample standard deviations across three fits or, for blood kNN recall, three resampling repetitions (Fig.~\ref{fig:route_generation}f and Supplementary Fig.~\ref{fig:supp_generation_extensions}b).}
\endgroup

Requesting a neutrophil path shifted nearly all predictions classified as monocytes to the neutrophil class. In the reverse comparison, all predictions classified as neutrophils shifted to the monocyte class. Alternative paths to the requested branch produced similar shifts. Sampling from matches based on expression alone had a much smaller effect (Fig.~\ref{fig:path_interventions}a--c and Supplementary Section~\hyperref[app:S3.16]{S3.16}). By day~4, the mean predicted profile projected close to the requested branch centre along the axis separating the two branches (Fig.~\ref{fig:path_interventions}d).

Across all starting cells, exchanging the leaf codes of the two paths had little effect on the predictions. Replacing several levels together generally shifted predictions further towards the requested branch, with the size of the shift depending on the levels exchanged. We used these previously unseen combinations to probe the fitted model (Fig.~\ref{fig:path_interventions}e,f).

\par\endgroup

\ifdefined\allMainLegends\else\clearpage\fi
\FloatBarrier
\section*{Discussion}\phantomsection\addcontentsline{toc}{section}{Discussion}
\begingroup\linespread{1.015}\selectfont\ifdefined\allMainLegends\else\linespread{1.09}\selectfont\setlength{\parskip}{3pt}\fi
For a single haematopoietic progenitor, SCLineage lets us compare predicted expression along a neutrophil path and a monocyte path at the same later time. Sampling paths for each starting cell preserved differences in fate proportions among clones (Fig.~\ref{fig:route_generation}d). Specifying a path redirected predictions even when the cell's eligible training matches included only the other branch (Fig.~\ref{fig:path_interventions}a--d). Barcodes support the comparison of fate proportions at the clone level~\cite{weinreb2020lineage}. A clone can contain both cell types even if each progenitor is restricted to one fate, so the two predicted profiles leave the developmental potential of that individual cell unresolved.

The comparison between full paths and terminal labels depends on when we change the input. During training, related branches update the same embeddings wherever their paths coincide (Figs.~\ref{fig:concept}b,c and \ref{fig:route_generation}c). At prediction time, substituting only the leaf preserves every ancestral code. Changing several levels together generally had a larger effect on branch predictions (Fig.~\ref{fig:path_interventions}e,f).

The value of sharing information depends on whether related cells continue to change in similar ways. In a local model of partial pooling~\cite{gelman2006multilevel}, sharing reduces the variance of a velocity estimate, but can introduce bias as the branches diverge (Supplementary Section~\hyperref[app:S2.5]{S2.5}). We tested prediction only one sampling interval ahead, fitting separate models to blood and pancreas (Figs.~\ref{fig:route_generation}a and \ref{fig:path_interventions}g and ref.~\cite{bastidasponce2019pancreas}). With more densely sampled time courses, one could ask when the predicted expression profiles first diverge and whether the same genes distinguish the two branches in later observations.
\par\endgroup
\section*{Methods}\phantomsection\addcontentsline{toc}{section}{Methods}
\linespread{1.0}\selectfont
\subsection*{Study design and data processing}

We evaluated continuous state organization and lineage reconstruction on CT34, a simulated branching process with known developmental time and ancestry. The simulation generated 100,000 cells with 900 genes across 34 states, including 20 terminal states (Figs.~2 and 3). Supplementary Section S1.1 describes the expression and sampling models.

We used the CoSpar release of the mouse LARRY haematopoiesis dataset~\cite{weinreb2020lineage,wang2022cospar}. It comprises 49,116 cells sampled on days 2, 4 and 6 (D2, D4 and D6). RNA profiles served as model inputs. Clonal barcodes linked early cells to sampled descendants for fate evaluation, and each day in turn provided a held-out population for expression prediction (Figs.~4 and 5).

For an independent test of forward prediction, we used the mouse pancreatic differentiation time course (GSE132188)~\cite{bastidasponce2019pancreas}. We trained on 14,675 cells from E13.5 and E14.5 and evaluated predictions against 10,886 E15.5 cells. Supplementary Section S1 describes the three datasets and their preprocessing.

For generation, we normalized expression to 10,000 counts per cell and log-transformed the counts after adding one. We selected genes and fitted all transformations, including principal component analysis (PCA)~\cite{pearson1901pca}, on training days alone. We used the same restriction for the representation, hierarchy and generator. In the separate LARRY fate inference analysis, the representation used RNA from all three days, including test clones. Supplementary Table~S1 specifies the fitting and evaluation cohorts.

\subsection*{Continuous state representation}

For an expression matrix $ \mathbf X\in\mathbb R^{N\times G} $, the semantic encoder $ \mathcal E_\phi $ maps each cell profile $ \mathbf x_i $ to a continuous representation (Fig.~\ref{fig:concept}a):

\begin{equation}\label{eq:cell-embedding}
\mathbf z_i=\mathcal E_\phi(\mathbf x_i),
\qquad
\mathbf z_i\in\mathbb R^d.
\end{equation}

A fully connected encoder maps gene expression to a 256-dimensional state. We trained it to preserve expression neighbourhoods across two views of the same cells.

We constructed the second view by mixing each cell with a randomly selected expression neighbour and adding Gaussian noise. For a batch of $B$ cells, $i$ indexes the original view and $j$ the augmented view. Four projection heads ($H=4$) map the encoder outputs to coordinates that we standardize across the two views.

We ranked squared expression distances between the two views, placing each matched pair first in its row and column. The zero-based row and column ranks, $r_{ij}$ and $q_{ij}$, define the reference affinity
\begin{equation}\label{eq:reference-affinity}
P_{ij}=\max\!\left(p_{\min},b^{(r_{ij}+q_{ij})/2}\right),
\qquad b=0.5,\quad p_{\min}=10^{-6}.
\end{equation}
For standardized coordinates $\widehat{\mathbf h}_i^{(m)}$ and $\widehat{\mathbf h}_j^{+(m)}$ in head $m$, let $d_{ij}^{(m)}=\kappa_m\|\widehat{\mathbf h}_i^{(m)}-\widehat{\mathbf h}_j^{+(m)}\|_2$. The head affinity is
\begin{equation}\label{eq:head-affinity}
K_{ij}^{(m)}=\left(1+\frac{(d_{ij}^{(m)}+10^{-9})^2}{\nu}\right)^{-(\nu+1)/2},\qquad
Q_{ij}^{(m)}=\frac{K_{ij}^{(m)}}{\sum_{k\ne i}K_{ik}^{(m)}}.
\end{equation}
The distance scales $\kappa_m$ allow the heads to emphasize different neighbourhood sizes. Normalization over the unmatched cells makes their affinities sum to one and allows the matched affinity to exceed one. We distinguish the two cases in the pair loss
\begin{equation}\label{eq:pair-loss}
\ell_{ij}^{(m)}=
\begin{cases}
-\log\big(Q_{ii}^{(m)}+\varepsilon\big), & i=j, \\[3pt]
-P_{ij}\log\big(Q_{ij}^{(m)}+\varepsilon\big)
-(1-P_{ij})\log\big(1-Q_{ij}^{(m)}+\varepsilon\big), & i\ne j,
\end{cases}
\qquad \varepsilon=10^{-8}.
\end{equation}

Each head emphasizes pairs with the largest losses for each original cell. Let $\theta_i^{(m)}$ denote the $k$th-largest loss in row $i$, with $k=\max\{1,\min(B,\lfloor\rho B\rfloor)\}$ for selection fraction $\rho$. The retained pairs are
\begin{equation}\label{eq:retained-pairs}
\Omega_m=\big\{(i,j):\ell_{ij}^{(m)}\geq\theta_i^{(m)}\big\},
\qquad N_m=|\Omega_m|.
\end{equation}
We include ties at the threshold and give the heads equal weight in the representation objective
\begin{equation}\label{eq:representation-loss}
\mathcal L_{\mathrm{repr}}
=\frac{1}{H}\sum_{m=1}^{H}
  \frac{1}{N_m}\sum_{(i,j)\in\Omega_m}\ell_{ij}^{(m)}.
\end{equation}
We back-propagate this loss through the heads to the encoder and use its output $\mathbf z_i$ for hierarchical assignment. Supplementary Sections S2.2 and S2.4 give training settings and numerical conventions.

\subsection*{Hierarchical codebook learning and assignment}

The hierarchical tree codebook (HTC) assigns each cell a path through a rooted binary tree (Fig.~\ref{fig:concept}b). With the encoder fixed, we learn code vectors in the continuous state space. At each level $\ell$ of the $L$ learned levels, $\mathcal C^{(\ell)}$ is the set of nodes, and $\mathbf W^{(\ell)}=\{\mathbf e_\ell(c):c\in\mathcal C^{(\ell)}\}$ is the corresponding set of vectors. Assignment starts at a virtual root $r$.

Codebook learning aligns cells and codes in both the cell-to-code and code-to-cell directions. Let $\mathcal Q_B(\mathbf a)$ denote the member of $B$ closest to $\mathbf a$ in squared Euclidean distance, subject to the parent--child constraint where applicable. Supplementary Section~\hyperref[app:S2.2]{S2.2} describes how we handle nodes with no eligible cells. The alignment term is

\begin{equation}\label{eq:directed-alignment}
\mathcal A(A\rightarrow B)
=
\frac{1}{|A|}
\sum_{\mathbf a\in A}
a_{\mathrm{align}}\big(\mathbf a,\mathcal Q_B(\mathbf a)\big),
\end{equation}

\begin{equation}\label{eq:alignment-error}
a_{\mathrm{align}}(\mathbf a,\mathbf b)
=\frac{1}{d}\left[
\|\mathbf b-\operatorname{sg}(\mathbf a)\|_2^2
+\beta_{\mathrm{align}}\|\operatorname{sg}(\mathbf b)-\mathbf a\|_2^2
\right],
\end{equation}

Here $d$ is the latent dimension, $\operatorname{sg}$ denotes stop-gradient and $\beta_{\mathrm{align}}=0.25$. For a batch $\mathbf Z$ containing both views, the level-specific objective is

\begin{equation}\label{eq:level-alignment-loss}
\mathcal L_{\mathrm{align}}^{(\ell)}
=
\mathcal A(\mathbf Z\rightarrow\mathbf W^{(\ell)})
+
\eta\,\mathcal A(\mathbf W^{(\ell)}\rightarrow\mathbf Z),
\end{equation}

where $\eta=2$ weights code-to-cell alignment. Below the first learned level, only children of the previously assigned parent are eligible. Both directions of alignment use this restriction.

For learned levels $\ell\ge2$, parent-local balance is computed from soft assignments on the same masked squared-distance matrix $\Delta_{ic}^{(\ell)}$. Entries outside the eligible siblings are $+\infty$. With $N_b$ original and augmented states in the latent batch,
\begin{equation}\label{eq:soft-code-usage}
p_{ic}^{(\ell)}=\operatorname{softmax}_{c}\!\left(-\frac{\Delta_{ic}^{(\ell)}}{\max(T_{\mathrm{bal}},10^{-6})}\right),
\qquad u_c=\frac{1}{N_b}\sum_i p_{ic}^{(\ell)}.
\end{equation}
For a parent $a$ with children $c_0(a)$ and $c_1(a)$, define $U_a=u_{c_0(a)}+u_{c_1(a)}$ and $q_a=u_{c_0(a)}/(U_a+10^{-8})$. The balance term is
\begin{equation}\label{eq:balance-loss}
\mathcal L_{\mathrm{bal}}^{(\ell)}=
\frac{\sum_a\operatorname{sg}(U_a)(q_a-1/2)^2}
{\sum_a\operatorname{sg}(U_a)+10^{-8}}.
\end{equation}
The first learned level contributes zero to the balance term. Averaging over levels gives

\begin{equation}\label{eq:htc-loss}
\mathcal L_{\mathrm{HTC}}
=
\frac{1}{L}\sum_{\ell=1}^{L}
\mathcal L_{\mathrm{align}}^{(\ell)}
+
\frac{\lambda_{\mathrm{bal}}}{L}\sum_{\ell=1}^{L}
\mathcal L_{\mathrm{bal}}^{(\ell)}.
\end{equation}

At inference, we assign a cell recursively to the nearest eligible child:

\begin{equation}\label{eq:path-assignment}
c_i^{(0)}=r,\qquad
c_i^{(\ell)}=\operatorname*{argmin}_{c\in\operatorname{Ch}(c_i^{(\ell-1)})}
\|\mathbf z_i-\mathbf e_{\ell}(c)\|_2^2,\qquad
\mathbf s_i=(c_i^{(1)},\ldots,c_i^{(L)}).
\end{equation}

Here $\operatorname{Ch}(c)$ is the set of children of node $c$. The same rule assigns new cells. Related paths share embeddings for their common ancestors, so the generator receives both coarse and fine branch information. The continuous state $\mathbf z_i$ retains variation within a path.

\subsection*{Source-anchored, path-conditioned flow matching}

The generator learns a velocity field between two observed training days by optimal-transport-coupled conditional flow matching (OT-CFM)~\cite{tong2024otcfm,lipman2023flowmatching} (Fig.~\ref{fig:concept}c). We represent expression by 64 principal components and standardize each component using fitting cells. The source cell sets the initial state. The inferred path conditions the velocity field and can also contribute to the choice of training pairs.

\paragraph{Training-day coupling.}
For source and target minibatches with observed standardized PCA states $\mathbf y_i^{\mathrm{src}}$ and $\mathbf y_j^{\mathrm{tgt}}$, the transport cost is
\begin{equation}\label{eq:route-transport-cost}
C_{ij}=\frac{D_{ij}}{\max(M,10^{-8})}
+\lambda_{\mathrm{route}}\left(1-\frac{\ell_{ij}}{L}\right),
\qquad
D_{ij}=\|\mathbf y_i^{\mathrm{src}}-\mathbf y_j^{\mathrm{tgt}}\|_2^2.
\end{equation}
Here $M$ is a robust distance scale (the median non-negligible squared distance between endpoints), and $\ell_{ij}$ is the length of the shared prefix of two paths of depth $L$. We sampled endpoint pairs from an entropic optimal transport coupling with uniform marginals~\cite{cuturi2013sinkhorn}. Pairing incorporated inferred path overlap for held-out D4 and D6 and used expression distance alone for held-out D2. All three models used full paths as velocity inputs.

\paragraph{Flow-matching objective and network.}
For a sampled pair of observed training endpoints $(\mathbf y_{\mathrm{src}},\mathbf y_{\mathrm{tgt}})$, we draw bridge time $t\sim\mathcal U(0,1)$ and noise $\boldsymbol\epsilon\sim\mathcal N(0,I_{64})$, and construct
\begin{equation}\label{eq:training-bridge}
\widetilde{\mathbf y}_t=(1-t)\mathbf y_{\mathrm{src}}+t\mathbf y_{\mathrm{tgt}}+\sigma\boldsymbol\epsilon,
\qquad
\mathbf u_t=\mathbf y_{\mathrm{tgt}}-\mathbf y_{\mathrm{src}}.
\end{equation}
Conditioned on the path $\mathbf s_{\mathrm{tgt}}$ of the observed training target, the network learns the displacement between the two unperturbed endpoints:
\begin{equation}\label{eq:flow-matching-loss}
\mathcal L_{\mathrm{CFM}}
=\mathbb E\left[\frac{1}{64}
\left\|\mathbf v_\theta(\widetilde{\mathbf y}_t,t,\mathbf s_{\mathrm{tgt}})
-(\mathbf y_{\mathrm{tgt}}-\mathbf y_{\mathrm{src}})\right\|_2^2\right].
\end{equation}
A residual network with feature-wise linear modulation (FiLM)~\cite{perez2018film} combines the current state, bridge time and embeddings of the target path to predict velocity. Thus, when D6 is held out, the conditioning paths come from observed D4 training cells. Supplementary Sections S2.3 and S2.4 give the architecture and training settings.

\paragraph{Source-anchored sampling and requested day.}
For population prediction, we sample source states and associated target paths from the training-day coupling. For a specified source cell, we sample a path from its matched target cells. If the source cell has no matches, we pool the matches of its eight nearest neighbours with available paths and sample from this pool. A direct request overrides the sampled path. In all cases, the original source cell determines the initial state.

Given a source state, generation solves
\begin{equation}\label{eq:sampling-dynamics}
\frac{\mathrm d\mathbf y(t)}{\mathrm dt}
=\mathbf v_{\mathrm{EMA}}(\mathbf y(t),t,\mathbf s_{\mathrm{tgt}}),
\qquad
\mathbf y(0)=\mathbf y_{\mathrm{src}}+\sigma\boldsymbol\epsilon.
\end{equation}
We integrate the velocity field using an exponential moving average of the fitted weights. The requested day determines the integration endpoint $t=\tau$:
\begin{equation}\label{eq:integration-time}
\tau=\frac{d_{\mathrm{query}}-d_{\mathrm{source}}}
{d_{\mathrm{target}}-d_{\mathrm{source}}},
\end{equation}
D4 prediction interpolates halfway between D2 and D6 ($\tau=0.5$). D6 prediction extrapolates D2-to-D4 transport, and D2 prediction extrapolates D6-to-D4 transport ($\tau=2$ in both cases). We invert the training transformations to recover gene expression.

\subsection*{Continuous representation evaluation in CT34}

We compared SCLineage, CellRank~2~\cite{weiler2024cellrank2}, StaVia~\cite{stassen2024stavia} and Monocle3~\cite{cao2019monocle3} on CT34. We visualized all 100,000 cells, then assessed hierarchical assignment on a fixed split of 80,000 training and 20,000 held-out cells. We measured agreement with reference states by normalized mutual information (NMI) at six resolutions across five fits. The separate 10,000-cell comparison summarizes three evaluation records per method; their independence could not be verified (Fig.~\ref{fig_benchmark}d).

For each of the 20 root-to-terminal lineages, we computed the Spearman correlation between ground-truth developmental time and distance from the root on the frozen neighbour graph of the continuous representation. We averaged the correlations equally across lineages within each seed, then summarized the resulting five seed-level means. We repeated the lineage-level calculation after excluding root cells to assess the contribution of the shared early population. Figure~\ref{fig_benchmark}e shows three examples selected post hoc for high correlations. All 20 lineages and all five seeds contributed to the overall estimate (Fig.~\ref{fig_benchmark}f).

\subsection*{Discrete lineage reconstruction in CT34}

For each method, we used five technical fits, the same root and 60 fixed root-to-terminal queries. We measured branch localization, directed-edge recovery and rooted ancestry by F1 score, and reference-distance preservation and temporal ordering along graph routes by Spearman correlation (Fig.~\ref{fig:lineage_structure}b).

For each local query, we compared the ordered sequence of inferred states with the reference and distinguished temporary bridges from transitions in the original graph. The regions illustrated in Supplementary Fig.~\ref{fig:supp_fig3_routes_ancestry}a were selected post hoc. Figure~\ref{fig:lineage_structure}a shows region I.

We classified traversed state transitions as correct, extra or reversed, and recorded missing reference edges. To evaluate terminal ancestry, we compared the descendant sets of the inferred and reference last common ancestors for all 190 pairs of terminal states, using one fixed representative per terminal state.

\subsection*{Clonal validation of fate inference in LARRY}

For LARRY fate inference, we fitted the representations to RNA measurements from all three sampling days, including expression profiles from the test clones. We used sampling days and mature D6 annotations to define the subsequent fate readouts. A fixed rule assigned 30\% of barcode-linked clone groups to development and 70\% to testing. We selected the analysis settings on the development groups and used the barcode-linked descendants of each test clone to evaluate its inferred fate composition.

Eligible clones had at least one early cell and three or more mature D6 descendants (375 clones for D2 and 978 for D4). We averaged early-cell fate estimates within each clone. Each method first used its own fate readout: shared hierarchical prefixes for SCLineage, endpoint absorption probabilities for CellRank~2~\cite{lange2022cellrank,weiler2024cellrank2}, terminal random walks for StaVia~\cite{stassen2021via,stassen2024stavia} and harmonic mixtures on the principal graph for Monocle3.

We used these native readouts to evaluate joint fate error from D4 to D6. For each clone, we compared the predicted and observed proportions of neutrophils, monocytes and all other fates combined. We measured their difference by the total variation distance in equation~\eqref{eq:fate-total-variation}.

\begin{equation}\label{eq:fate-total-variation}
\operatorname{TV}(\mathbf p,\mathbf q)
=
\frac{1}{2}
\sum_{k\in\{N,M,O\}}|p_k-q_k|.
\end{equation}

Here $\mathbf p$ and $\mathbf q$ are the predicted and observed fate distributions for one clone. We also measured absolute error in conditional neutrophil bias, $p_N/(p_N+p_M)$. All 978 eligible clones contributed to the joint error and 672 had defined conditional bias in both the observations and every method (Fig.~\ref{fig:clonal_validation}d).

We also compared the SCLineage, diffusion~\cite{haghverdi2015diffusion} and principal component representations with a common day-ordered readout. A fate was present if at least one mature D6 descendant had that annotation. Across all eligible clones, we computed the area under the receiver operating characteristic curve and average precision for each of ten fates and averaged each metric equally across fates. Individual clones shown in the figures were selected post hoc.

\subsection*{Evaluation of generation at held-out time points}

We compared SCLineage, TIGON~\cite{sha2024tigon} and scDiffEq~\cite{vinyard2025scdiffeq} on D4 interpolation, D6 forward prediction and D2 backward prediction. For each task, all three methods used the same training cells, held-out population and 2,002 training-selected genes. Each generated 4,000 cells per seed across three seeds for comparisons of gene means and distributional distances.

Population predictions started from D2 for the D4 and D6 tasks and from D6 for the D2 task. TIGON and scDiffEq used the same source-cell draws. SCLineage sampled sources through its training-day coupling, so all three methods were matched by source day. We kept each baseline's configuration fixed across tasks.

For backward prediction, we selected the generator using D4 validation sliced Wasserstein distance within the D4/D6 training data. We withheld 20\% of each training day's cells from generator endpoint fitting during selection. We accessed D2 outcomes only after fixing the configuration and models.

We assessed population-mean expression by Pearson correlation across genes. In a common training-fitted principal component space, we measured distributional agreement by sliced Wasserstein distance~\cite{liutkus2019sliced} and Gaussian-kernel maximum mean discrepancy~\cite{gretton2012kernel}. Distances were averaged over five matched-size resamples per seed.

We defined coverage (recall) as the fraction of observed cells inside a generated-cell neighbourhood, using the fifth-nearest generated neighbour to set each radius~\cite{kynkaanniemi2019precision}. We summarize distances across three model seeds and recall across three resampling repetitions (Fig.~\ref{fig:route_generation}f). Supplementary Section S2.4 gives the scoring protocol and Supplementary Fig.~S11 reports the results.

\subsection*{Source-clone fate correspondence of generated states}

We used the same clone-group split to evaluate D6 generation from 530 D2 source cells belonging to 375 eligible test clones. Each clone had at least one D2 source and at least three mature D6 descendants. Each method generated 32 D6 states per source cell, or 16,960 states per seed. The generators and their preprocessing were fitted on D2 and D4 expression, including RNA from the D2 source cohort. We reserved the test clones' mature D6 expression and descendant fates for evaluation. SCLineage selected paths from its training-day bank conditional on the source cell. All methods used the same source cells and the same three-class readout (Fig.~\ref{fig:route_generation}d).

A common logistic readout trained on mature D6 cells from 172 development clones estimated neutrophil, monocyte and other fate probabilities. We averaged predictions across generated states for each source cell, preserving TIGON's growth weights, then equally across source cells in each clone. We compared these estimates with the barcode-linked mature D6 descendants. For clone $c$, error was
\begin{equation}\label{eq:clone-total-variation}
\operatorname{TV}_c=\frac{1}{2}\sum_{k=1}^{3}\left|\widehat p_{ck}-p_{ck}\right|,
\end{equation}
where $\widehat p_{ck}$ and $p_{ck}$ are the predicted and observed proportions for fate $k$. We averaged the errors with equal weight per clone. For the shuffled control, we permuted complete SCLineage fate vectors among the clones 1,000 times per model seed. Each permutation assigned every clone a different clone's vector and preserved the overall clone-averaged fate distribution.

\subsection*{Forward generation in pancreatic differentiation}

We refitted each method to E13.5 and E14.5 and generated 4,000 E15.5 cells per seed. All methods used the same training cohort and 2,000 training-selected genes. We compared the predictions with all 10,886 held-out cells for mean expression and used the same training-fitted space and resampling protocol as in LARRY for distributional distances and coverage. We summarized each metric across three model seeds (Fig.~\ref{fig:path_interventions}g and Supplementary Fig.~\ref{fig:supp_generation_extensions}b).

\subsection*{Ablation of hierarchical path conditioning}

For LARRY D6 prediction, we compared three inputs to the velocity network: no path, the HTC leaf embedding alone or the full eight-level path. All variants used the same hierarchy-aware coupling, frozen encoder and codebook, parameter count, source sampling rule and training settings. This comparison isolates the contribution of path information supplied to the network.

We scored each variant against the held-out D6 cells. Precision is the fraction of generated cells inside an observed-cell neighbourhood; recall measures coverage in the opposite direction. Each radius is the distance to the fifth nearest neighbour in its own population. Figure~\ref{fig:route_generation}c summarizes distributional discrepancy across seeds and precision and recall across three repetitions.

\subsection*{Population precision, recall and biological-feature evaluations}

We evaluated precision and recall for all three methods at each held-out day using the neighbourhood definitions above.

A common 12-class readout estimated cell-type proportions in each generated population. We measured total-variation distance to the observed annotated proportions and to the proportions obtained by applying the same readout to the observed cells.

We also compared progenitor, monocyte and neutrophil marker programmes across methods, using the same available genes. We measured absolute differences in mean programme scores and first-order Wasserstein distances between score distributions, weighting the three programmes equally.

\subsection*{Source-state and endpoint-pairing diagnostics}

With a separately fitted model, we compared the source cells, their noise-perturbed initial states and their generated endpoints against the same observed target population. Using common source draws isolated changes during initialization and transport.

We also compared independent random pairing with optimal transport on the same training endpoints. We recorded the transport cost and the distance between paired paths under each rule. In D2 the pairing cost depended only on expression.

\subsection*{HTC and clustering on shared representations}

We compared HTC and $k$-means on the same frozen CT34 representation at 16 clusters. Both used 80,000 cells for fitting and were evaluated on the same 20,000 held-out cells by NMI and adjusted Rand index across five encoder fits.

To assess agreement across resolutions within one fitted representation, we compared HTC, $k$-means and bisecting $k$-means on all 100,000 cells at six resolutions from 2 to 64 groups.

\subsection*{Visualization of generated populations}

For Figs.~\ref{fig:route_generation}b and \ref{fig:path_interventions}a,b, we fitted a common UMAP~\cite{mcinnes2018umap} to observed cells using genes shared across folds, then projected generated states onto the fixed map. These transformations were used only for display.

For Fig.~\ref{fig:route_generation}b, all methods used the same 30 D2 source cells. The contours enclose 90\% of the estimated density of the annotated D6 cells in each branch. We displayed the same unconditioned predictions for each comparator against both references and requested the corresponding path from SCLineage. The population benchmarks used separate draws.

In each held-out gene-expression plot, we labelled the gene with the largest absolute difference between observed and predicted mean expression.

\subsection*{Matched-population OT-CFM comparison}

We compared SCLineage with an OT-CFM baseline that used expression distance for pairing and received no path input. Each method generated populations from the same source day for each of the three LARRY tasks. We compared mean expression, distributional distances, precision and recall across three model seeds.

\subsection*{Paired branch switching under controlled path requests}

For Supplementary Fig.~\ref{fig:branch_switching}, we crossed two network inputs (no path or the full path) with two pairing rules (expression alone or expression and hierarchy). For each fit, we selected D4 paths enriched for neutrophil or monocyte annotations. We changed the requested path while holding the 530 D2 source cells, initial noise and D6 prediction time fixed, generating 32 states per source cell and request.

A fixed expression classifier trained on annotated D2 and D4 cells scored every prediction. We measured how switching the requested path changed neutrophil and monocyte probabilities in the requested direction. We summarized the paired effect across three model seeds and estimated clone-sampling uncertainty by paired bootstrap. This tests the response of the model to the requested path.

For Fig.~\ref{fig:path_interventions}a--d, we held the model trained with hierarchy-aware OT and full-path input fixed. We selected source cells with eligible matches to a single branch and requested the other branch. We scored the paired predictions at 17 equally spaced times and projected their standardized expression coordinates onto the line joining the observed D4 branch centres.

For Fig.~\ref{fig:path_interventions}e,f, we replaced selected levels of each path with the corresponding codes from the other path. We measured the change in $50(1+p_{\mathrm{target}}-p_{\mathrm{original}})$ relative to the intact original path, using probabilities on a 0--1 scale, and averaged over the two directions. Supplementary Section~\hyperref[app:S3.16]{S3.16} gives the sampling and resampling procedures.

\subsection*{Statistical analysis and implementation}

CT34 summaries include all five technical fits for each benchmark. For generation experiments we distinguish variation across model seeds from variation across cell resamples. We report sample standard deviations for the indicated unit of repetition.

For LARRY fate inference, we held model predictions fixed and resampled whole clones, using the same clone indices for every method. We used percentile 95\% intervals for paired differences. For the ten-fate readout, bootstrap samples had to contain both positive and negative clones for every fate.

For source-clone generation, we averaged each clone's errors over seeds before resampling the 375 test clones. These intervals measure clone-sampling uncertainty conditional on the fits. Supplementary Section S2.4 records the resampling counts and settings.

We implemented SCLineage in PyTorch and fitted the encoder, hierarchical codebook and conditional generator in succession. Supplementary Section S2 gives the settings for each experiment.

\subsection*{Data availability}

The LARRY data are available through the CoSpar haematopoiesis data release described above. The pancreatic single-cell RNA-sequencing data are available from GEO under accession \href{https://www.ncbi.nlm.nih.gov/geo/query/acc.cgi?acc=GSE132188}{GSE132188}. The synthetic CT34 dataset can be reproduced using the study-specific generator. Dataset provenance, cohort definitions and evaluation procedures are specified in the Supplementary Information.

\subsection*{Code availability}

The SCLineage repository is \url{https://github.com/23145925/sclineage}. The source code corresponds to commit \href{https://github.com/23145925/sclineage/tree/5de1709d9d69962dd95136ac89613690dc5bfcfd}{\texttt{5de1709}} and the CT34 demonstration to release \href{https://github.com/23145925/sclineage/releases/tag/ct34-v1.0.0}{\texttt{ct34-v1.0.0}}. Access is restricted during peer review. The source code and demonstration will be made public before publication.

\subsection*{Author contributions}

Xichen Yan contributed to the study design and methodology, evaluated lineage reconstruction and path-conditioned cell-state generation, analysed the results, prepared the figures and revised the manuscript. Mengran Li contributed to the benchmark comparisons, checked the results against the reference data and revised the manuscript. Bingo Wing-Kuen Ling curated the single-cell datasets, checked the analyses and revised the manuscript. Fuji Yang and Stan Z. Li contributed to the study design, supervised the research and revised the manuscript. Zelin Zang contributed to the study design and methodology, developed the SCLineage software, analysed the data, wrote the initial draft and supervised the project.

\subsection*{Funding}

This research received no external funding.

\subsection*{Competing interests}

The authors declare no competing interests.
\par\linespread{1}\selectfont

\phantomsection\addcontentsline{toc}{section}{References}
\bibliography{bib/SCLineage}
\clearpage
\begingroup
\nolinenumbers
\section*{Appendix: Supplementary Information}
\setcounter{table}{0}
\renewcommand{\thetable}{S\arabic{table}}
\setcounter{figure}{0}
\renewcommand{\figurename}{Supplementary Fig.}
\renewcommand{\thefigure}{S\arabic{figure}}
\renewcommand{\theHfigure}{S\arabic{figure}}
\setcounter{equation}{0}
\renewcommand{\theequation}{S\arabic{equation}}
\renewcommand{\theHequation}{SI.\arabic{equation}}
\setlength{\tabcolsep}{3pt}
\renewcommand{\arraystretch}{1.15}
\begingroup
\pdfbookmark[1]{Appendix contents}{appendix-contents}
\noindent{\large\bfseries Contents\par}
\smallskip
\normalfont\fontsize{10.4}{13.0}\selectfont
\setlength{\parindent}{0pt}
\setlength{\parskip}{0pt}
\setlength{\parfillskip}{0pt}
\newcommand{\contentsrow}[3]{%
  \noindent\hspace*{#1}\hyperref[#2]{#3}\nobreak\enspace
  \leaders\hbox to .65em{\hss.\hss}\hfill\nobreak\enspace
  \makebox[1.65em][r]{\hyperref[#2]{\pageref*{#2}}}\par}
\newcommand{\contentssection}[1]{%
  \addvspace{4pt}\contentsrow{0pt}{app:#1}{\bfseries\nameref*{app:#1}}}
\newcommand{\contentssubsection}[1]{%
  \contentsrow{1em}{app:#1}{\nameref*{app:#1}}}
\newcommand{\contentsasset}[3]{%
  \contentsrow{1em}{#2}{\textbf{#1~\ref*{#2}}\enspace #3}}
\contentssection{S1}
\contentssubsection{S1.1}
\contentssubsection{S1.2}
\contentssubsection{S1.3}
\contentssection{S2}
\contentssubsection{S2.1}
\contentssubsection{S2.2}
\contentssubsection{S2.3}
\contentssubsection{S2.4}
\contentssubsection{S2.5}
\contentssection{S3}
\contentssubsection{S3.1}
\contentssubsection{S3.2}
\contentssubsection{S3.3}
\contentssubsection{S3.4}
\contentssubsection{S3.5}
\contentssubsection{S3.6}
\contentssubsection{S3.7}
\contentssubsection{S3.8}
\contentssubsection{S3.9}
\contentssubsection{S3.10}
\contentssubsection{S3.11}
\contentssubsection{S3.12}
\contentssubsection{S3.13}
\contentssubsection{S3.14}
\contentssubsection{S3.15}
\contentssubsection{S3.16}
\contentssection{S4}
\contentsasset{Fig.}{fig:supp_fig3_routes_ancestry}{Local routes and shared terminal ancestry}
\contentsasset{Fig.}{fig:supp_fig4_paired}{Paired differences in clonal-fate error}
\contentsasset{Fig.}{fig:supp_htc_scaffold}{HTC scaffold and CT34 state key}
\contentsasset{Fig.}{fig:supp_clonal_heatmap}{Observed-fate probabilities in selected clones}
\contentsasset{Fig.}{fig:updated_quality}{Generation quality across three tasks}
\contentsasset{Fig.}{fig:updated_transport}{Transport, endpoint pairing and responses to branch requests}
\contentsasset{Fig.}{fig:updated_htc}{HTC performance across resolutions}
\contentsasset{Fig.}{fig:updated_biology}{LARRY cell composition and marker programmes}
\contentsasset{Fig.}{fig:supp_ct34_benchmarks}{Multiscale state and lineage recovery in CT34}
\contentsasset{Fig.}{fig:supp_clonal_benchmarks}{Clonal fate inference with two readouts}
\contentsasset{Fig.}{fig:supp_generation_benchmarks}{Gene expression, distribution and coverage in LARRY}
\contentsasset{Fig.}{fig:supp_path_ablation}{Path input in D6 forward prediction}
\contentsasset{Fig.}{fig:supp_generation_extensions}{Clonal fidelity in LARRY and prediction in pancreas}
\contentsasset{Fig.}{fig:otcfm_matched_population}{Matched-population comparison with OT-CFM}
\contentsasset{Fig.}{fig:branch_switching}{Fate predictions under paired path requests}
\addvspace{4pt}{\raggedright\bfseries Supplementary tables\par}
\contentsasset{Table}{tab:information_isolation}{Information use and evaluation targets}
\contentsasset{Table}{tab:key_representation_settings}{Representation learning and HTC settings}
\contentsasset{Table}{tab:key_generation_settings}{Source-anchored CFM settings}
\endgroup
\clearpage

\noindent Section S1 describes the datasets and preprocessing, Section S2 the evaluation design, model settings and theory of path sharing, Section S3 the results for Figs.~2--6 and the additional experiments, and Section S4 the supplementary figures. The source data contain numerical results. Tables S1--S3 document the experimental design and model settings.

\subsection*{S1 Datasets and preprocessing}\label{app:S1}\addcontentsline{toc}{subsection}{S1 Datasets and preprocessing}
\subsubsection*{S1.1 CT34 synthetic benchmark}\label{app:S1.1}\addcontentsline{toc}{subsubsection}{S1.1 CT34 synthetic benchmark}

\begingroup\sloppy\def\UrlBreaks{\do\_\do\.}
Figs.~2 and 3 use the CT34 synthetic structural benchmark, archived as \path{sclineage_structural_L3_100k}. The simulation output is stored under \path{yxc_structural_ladder_v2}, with its manifest in \path{sclineage_structural_L3_100k.manifest.json} and reference annotations in \path{sclineage_structural_L3_100k.gt.json}. The analysis input is \path{sclineage_structural_L3_100k_norm1e4_log1p.h5ad}, the archived version with per-cell total normalization to 10,000 and log1p transformation.
\par\endgroup

\paragraph{Reference tree and cell populations.}
We generated CT34 with \path{generate_structural_ladder_v2.py}, using its L3 configuration and NumPy generator seed 253. The script first builds a five-edge binary spine, then splits additional eligible leaves to obtain 14 branching states: nine binary and five ternary. Candidate leaves at least two levels below the maximum depth receive sampling weight 2.5; those one level below it receive weight 0.45. The resulting tree contains 34 states including the root, 33 directed edges and 20 terminal states, with maximum depth five. Edge lengths are independently drawn from a uniform distribution on $[0.45,2.25]$ and rounded to three decimals. The generated edges, lengths, root-to-terminal paths and topology hash match the archived CT34 manifest.

The 100,000 cells are allocated by multinomial sampling over the reference states. Unnormalized sampling weights are 0.32 for the root and $0.012+0.026/(1+d)$ for a nonterminal state at depth $d$. Terminal-state weights form a geometrically spaced sequence from 0.20 to 0.008, randomly permuted across the 20 terminals. Each terminal state is then assigned at least 2,000 cells by transferring any deficit from the most abundant state. These steps reproduce all 34 archived state counts and provide both densely sampled progenitor regions and unequal terminal-state abundances.

\paragraph{Continuous states and expression generation.}
The reference tree is embedded in 24 latent dimensions. Each child edge starts at its parent's endpoint; its direction is initialized as a standard normal vector, adjusted by subtracting 0.25 times its projection onto the parent's direction, and normalized to unit length. For cells assigned to the root, a terminal state or an intermediate state, the local edge coordinate $u$ follows $\operatorname{Beta}(1.2,4.5)$, $\operatorname{Beta}(3.5,1.25)$ or $\operatorname{Uniform}(0.02,0.98)$, respectively. Root cells occupy a segment of length $0.32u$ along the root direction; other cells interpolate between the corresponding parent and child endpoints. Independent Gaussian noise with standard deviation 0.018 is added in each latent dimension.

A $24\times900$ loading matrix with independent $\mathcal N(0,0.48^2)$ entries maps latent coordinates to gene effects; loadings for the first 70 genes are multiplied by 0.25. Baseline expression intensity is $\exp[\operatorname{clip}(-3.15+\mathbf z\mathbf W,-5,1.35)]$. The first 70 genes additionally receive a shared temporal programme $0.08+0.42t$, and genes 71--90 receive a transient programme $0.35\sin(\pi u)$. Reference time is $t=0.08u$ for root cells, $t=0.82+0.18u$ for terminal-state cells and $t=(d-1+u)/5$ for intermediate states. Each cell's intensities are multiplied by a lognormal factor with log-mean $-0.5(0.10)^2$ and log-standard deviation 0.10. Counts are then drawn independently from Poisson distributions, and each positive count is set to zero with probability 0.045. The dropout parameter specifies zeroing after count sampling; the final matrix zero fraction is 0.8864474. Six uniformly sampled batch labels serve only as metadata, with no batch-specific expression shift.

\paragraph{Reference annotations and analysis input.}
For each cell, reference fate probabilities are proportional to the abundances of terminal states descending from its assigned state. The probabilities are mixed with a 4\% uniform component over all 20 terminals, and a reference terminal fate label is sampled from this mixture. Reference state, developmental time, directed tree, fate probabilities and root/terminal indicators are retained separately from the expression features. The data-generation seed differs from the model-fitting seeds.

Reference-state labels quantify state agreement (including held-out NMI), the directed reference tree defines branching, edge and ancestor recovery, and simulator-provided developmental time evaluates within-lineage ordering. Reference-tree distances additionally support the common distance-preservation evaluation. Reference annotations enter evaluation and root/query selection only; HTC learns from the expression-derived representation. The six HTC levels index structural resolution, with biological reference time recorded separately. The full-data comparison uses the 100,000-cell reference; the separate cell-holdout analysis uses the fixed 80,000/20,000 split with fitted preprocessing restricted to training cells. Supplementary Fig.~\ref{fig:supp_ct34_benchmarks}a reports held-out state agreement across seeds 42--46. Fig.~\ref{fig_benchmark}e,f shows within-lineage ordering for seed 45 and summarizes the five fits in panel f. Fig.~\ref{fig:lineage_structure}a illustrates routes from calibration seed 43, panel b summarizes structural scores across seeds 44--48, and panel c shows graphs from seed 44. Section S2.1 specifies the evaluation cohorts and model-development context.

\medskip
\subsubsection*{S1.2 LARRY mouse haematopoiesis}\label{app:S1.2}\addcontentsline{toc}{subsubsection}{S1.2 LARRY mouse haematopoiesis}

LARRY (lineage and RNA recovery) profiles mouse haematopoietic differentiation by combining single-cell transcriptomes with expressed clonal barcodes. The original study is Weinreb, Rodriguez-Fraticelli, Camargo and Klein, \textit{Lineage tracing on transcriptional landscapes links state to fate during differentiation}, \textit{Science} \textbf{367}, eaaw3381 (2020), doi: \href{https://doi.org/10.1126/science.aaw3381}{10.1126/science.aaw3381}~\cite{weinreb2020lineage}. We used the clonal subset distributed through CoSpar~\cite{wang2022cospar} as \path{LARRY_adata_preprocessed.h5ad}, available at \url{https://kleintools.hms.harvard.edu/tools/downloads/cospar/LARRY_adata_preprocessed.h5ad}. The \href{https://cospar.readthedocs.io/en/latest/cospar.datasets.hematopoiesis.html}{CoSpar dataset documentation} describes this release as the cells with clonal labels measured at three time points. This is distinct from the larger original study collection and from the heterogeneous-clone subsample.

The downloaded file contains 49,116 cells and 25,289 gene features: 4,585 cells at day 2 (D2), 14,962 at day 4 (D4) and 29,569 at day 6 (D6). We included all 49,116 cells and then applied the eligibility criteria for each clonal evaluation. Sampling times, state annotations and clone memberships are provided in \path{obs['time_info']}, \path{obs['state_info']} and \path{obsm['X_clone']}, respectively. The supplied \path{X} matrix contains nonnegative, linear library-normalized expression rather than raw integer UMI counts. CP10K/log1p processing rescales each cell to a total of 10,000 and applies one \(\log(1+x)\) transformation.

\paragraph{Clonal analysis (Fig.~4).}
Before selecting features, we screened gene names against \path{celltag|larry|barcode|wpre|egfp} (case insensitive) to exclude identifiable barcode/transgene features; no features in this release matched the exclusion rule. We normalized expression across all retained genes, selected 2,000 highly variable genes by the Seurat dispersion criterion, centred and scaled their logCP10K values per gene, and applied 64-component PCA. Feature selection, scaling and PCA used RNA observations from all three days. The encoder/HTC input contained expression and a constant training-group field, with barcode memberships, day labels, state annotations and supplied embedding coordinates removed. The fate readouts then used sampling day and mature D6 annotations; barcodes defined the outcome reference and clone-group split. Fig.~4 therefore tests outcomes in held-out clone groups after transductive expression fitting. Eligible test clones require at least one cell on the relevant early day and at least three mature D6 descendants, giving 375 D2-to-D6 and 978 D4-to-D6 test clones.

\paragraph{Held-out-day generation (Fig.~5).}
Three separate folds used D2+D6 to predict D4, D2+D4 to predict D6, and D4+D6 to predict D2. Their training/evaluation cell counts were 34,154/14,962, 19,547/29,569 and 44,531/4,585, respectively. After the same barcode/transgene-name screening, per-cell CP10K normalization and log1p transformation were applied over all retained genes before feature subsetting. Each fold selected 2,000 training-day HVGs and added the available prespecified progenitor, monocyte and neutrophil marker-programme genes, yielding 2,002 features per fold. The selected gene lists may differ across folds. We fitted gene means and standard deviations, PCA64, the encoder, HTC and the generator on that fold's training days, then transformed target-day observations with the frozen parameters for evaluation. All three generation methods used the same fold-specific gene list and held-out population for scoring. SWD, RBF-MMD and kNN recall used the common training-fitted 64-dimensional PCA evaluation space. The 697 genes shared across folds were used for the display map in Figs.~\ref{fig:route_generation}b and \ref{fig:path_interventions}a,b. The post-generation visualization maps described in Methods may include observed target-day cells; model fitting uses the training-derived representations. Section S2.1 details model selection and the evaluation protocol.

\subsubsection*{S1.3 Pancreatic epithelial differentiation}\label{app:S1.3}\addcontentsline{toc}{subsubsection}{S1.3 Pancreatic epithelial differentiation}

The pancreatic dataset was obtained from GEO accession \href{https://www.ncbi.nlm.nih.gov/geo/query/acc.cgi?acc=GSE132188}{GSE132188}~\cite{bastidasponce2019pancreas}. We matched the authors' quality-controlled cell identifiers to raw counts. The dataset contains 10,790 E12.5, 5,042 E13.5, 9,633 E14.5 and 10,886 E15.5 cells, totalling 36,351 pancreatic epithelial and reporter-enriched cells. The final forward-prediction experiment used E13.5 and E14.5 for fitting and E15.5 for evaluation. Feature selection and transformations were fitted on the E13.5/E14.5 training cohort, using 2,000 training-selected genes and PCA64. Exact cell identifiers, feature lists and fitted transformations were retained in the experiment records.

\FloatBarrier
\subsection*{S2 Experimental design and key configurations}\label{app:S2}\addcontentsline{toc}{subsection}{S2 Experimental design and key configurations}
\subsubsection*{S2.1 Evaluation cohorts and model selection}\label{app:S2.1}\addcontentsline{toc}{subsubsection}{S2.1 Evaluation cohorts and model selection}

We evaluated cell-state organization in held-out cells, barcode-supported outcomes in held-out clone groups, and expression profiles at held-out sampling days (Table~\ref{tab:information_isolation}).

The CT34 full-data benchmark uses the complete 100,000-cell reference. Its separate 80,000/20,000-cell analysis fits preprocessing and models on the training cells and evaluates all six HTC levels and seeds 42--46 on the held-out cells. The structural scores in Fig.~\ref{fig:lineage_structure}b summarize five fits (seeds 44--48).

Fig.~\ref{fig_benchmark}d reports a separate analysis with 10,000 cells per record. The mean across three records per method and the corresponding sample standard deviations are supplied in \path{source_data_representation_10k.csv}.

For LARRY clonal validation, we fitted the representation to RNA from D2, D4 and D6 and used barcode associations to split clone groups into 30\% development and 70\% testing. We evaluated fate correspondence over all eligible test clones. Shared barcodes identify clonal origin and descendant fate composition; directed cell-by-cell genealogies remain unresolved. We selected the displayed clones post hoc to illustrate their inferred fates; cohort estimates include all eligible test clones.

For each generation fold, target-day expression is excluded from fitted features, PCA, the encoder, HTC and CFM. For backward prediction of D2, we selected configuration R01 using the sliced Wasserstein distance on the D4 validation cells. Only D4 and D6 data were available during model selection. The internal 80/20 split separated generator-fitting and validation endpoints; PCA and routing were fitted on all D4/D6 cells. All three final models were frozen before their D2 predictions were scored. The forward predictions in Fig.~\ref{fig:route_generation}b are projected onto an observed-cell reference built for visualization. The three-method comparison in Fig.~\ref{fig:route_generation}f uses the complete held-out-day evaluation cohort and identical scoring rules for every method.

\paragraph{Additional clone and pancreatic generation experiments.}
We carried the original configurations of all three methods into these experiments without retuning. For source-clone generation, we fitted the common fate readout on the 172 development clones and applied it to the 375 test clones. For pancreatic generation, we fitted models to E13.5/E14.5 cells and evaluated them against E15.5 cells. Each method kept its configuration across metrics and all three seeds (42--44); methods shared the training cohort, evaluation reference, generated sample count and scoring rules within each task.

\paragraph{CT34 evaluation records.}
For Fig.~2a, we aligned all four representations by the same 100,000 cell identifiers and used the same simulation annotations. For Supplementary Fig.~\ref{fig:supp_ct34_benchmarks}a, we computed state NMI from held-out assignments at six levels in each of five fits. For Fig.~\ref{fig_benchmark}e,f, we calculated within-lineage rank correlations from cell-level graph distances and reference times for all 20 lineages in each fit. Summaries include every prespecified level, lineage and seed.

\begin{table}[!htbp]
\centering\fontsize{8.4}{9.8}\selectfont
\caption{Information use and evaluation targets across experiments.}
\label{tab:information_isolation}
\renewcommand{\arraystretch}{1.02}
\sffamily
\setlength{\heavyrulewidth}{0.85pt}
\setlength{\lightrulewidth}{0.4pt}
\setlength{\belowrulesep}{0.42ex}
\setlength{\aboverulesep}{0.42ex}
\begin{tabular}{@{}>{\raggedright\arraybackslash}p{0.19\linewidth}>{\raggedright\arraybackslash}p{0.29\linewidth}>{\raggedright\arraybackslash}p{0.27\linewidth}>{\raggedright\arraybackslash}p{\dimexpr0.25\linewidth-6\tabcolsep\relax}@{}}
\toprule
\textbf{Analysis} & \textbf{Fitted information} & \textbf{Evaluation separation} & \textbf{Evaluation target} \\
\midrule
CT34 cell holdout (Fig.~2) & 80,000 training cells for preprocessing and model fits. & 20,000 cells; six HTC levels; seeds 42--46. & Multiscale assignment consistency within CT34. \\
\addlinespace[2.7pt]
CT34 structure (Fig.~3) & All CT34 cells. Calibration display, seed 43; five-fit scores, seeds 44--48. & Fixed reference root and common route queries. & Branching, edges, ancestry, distances and ordering along graph routes. \\
\addlinespace[2.7pt]
LARRY clonal fates (Fig.~4) & All-day RNA for representation learning; development clone groups for readout settings. & 70\% test clone groups after setting selection. & Barcode-supported clonal outcome prediction. \\
\addlinespace[2.7pt]
LARRY generation (Fig.~5) & The two designated training days for each fold. & Entire target day excluded from model fitting. & Population-mean expression, cell-state distribution distances and coverage. \\
\addlinespace[2.7pt]
LARRY source-clone generation & D2/D4 RNA for generation; development clones for the common fate readout. & 375 D2-to-D6 test clones; 530 source cells. & Generated fate proportions versus barcode-linked descendants. \\
\addlinespace[2.7pt]
LARRY path requests (Fig.~\ref{fig:path_interventions}a--f) & D2 and D4 expression, with paths inferred at D4. & 530 sources, including 343 with one eligible branch in at least one fit. & Paired predictions for the same cell and initial noise. \\
\addlinespace[2.7pt]
Pancreatic forward generation (Fig.~\ref{fig:path_interventions}g) & E13.5/E14.5 RNA for fitting with fixed model configurations. & E15.5 population; 10,886 reference cells. & Gene-mean accuracy, distribution distances and state coverage. \\
\bottomrule
\end{tabular}
\end{table}
\FloatBarrier
\subsubsection*{S2.2 Representation learning and HTC settings}\label{app:S2.2}\addcontentsline{toc}{subsubsection}{S2.2 Representation learning and HTC settings}

Tables~\ref{tab:key_representation_settings} and \ref{tab:key_generation_settings} summarize the principal settings used for the reported results. The CT34 and LARRY analyses use experiment-specific training schedules and feature sets.

\begin{table}[!ht]
\centering
\small
\caption{Key settings for continuous representation learning and HTC fitting. Epochs refer to the two successive training stages. PCA dimensions refer to the expression-space neighbour construction; the semantic encoder uses the selected gene-expression features.}
\label{tab:key_representation_settings}
\renewcommand{\arraystretch}{1.11}
\sffamily
\setlength{\heavyrulewidth}{0.85pt}
\setlength{\lightrulewidth}{0.4pt}
\setlength{\belowrulesep}{0.42ex}
\setlength{\aboverulesep}{0.42ex}
\begin{tabular}{@{}>{\raggedright\arraybackslash}p{0.32\linewidth}>{\centering\arraybackslash}p{0.20\linewidth}>{\centering\arraybackslash}p{0.20\linewidth}>{\centering\arraybackslash}p{\dimexpr0.28\linewidth-6\tabcolsep\relax}@{}}
\toprule
\textbf{Setting} & \textbf{CT34 (Figs.~2,3)} & \textbf{LARRY (Fig.~4)} & \textbf{LARRY (Fig.~5)} \\
\midrule
Input gene features & 900 & 2,000 HVGs & 2,002 per fold \\
PCA dimensions & 64 & 64 & 64 \\
Semantic latent dimensions & 256 & 256 & 256 \\
Encoder hidden width & 256 & 256 & 256 \\
Repeated hidden blocks & 2 & 2 & 2 \\
Total encoder linear transformations & 5 & 5 & 5 \\
Representation epochs & 30 & 120 & 120 \\
HTC epochs & 150 & 60 & 60 \\
Learned HTC levels & 6 & 8 & 8 \\
Optimizer & AdamW & AdamW & AdamW \\
Learning rate & \(4\times10^{-3}\) & \(4\times10^{-3}\) & \(4\times10^{-3}\) \\
Training batch size & 512 & 128 & 128 \\
Augmentation neighbours \(k\) & 120 & 120 & 120 \\
Latent-kernel \(\nu\) / \texttt{exp\_b} & 2.0 / 0.5 & 0.15 / 0.5 & 0.15 / 0.5 \\
Visualization heads \(H\) & 4 & 4 & 4 \\
Head distance scales & 1, 2, 10, 20 & 1, 2, 10, 20 & 1, 2, 10, 20 \\
Alignment \(\beta_{\mathrm{align}}\) / \(\eta\) & 0.25 / 2 & 0.25 / 2 & 0.25 / 2 \\
Model seeds & 42--46 (Fig.~\ref{fig_benchmark}e,f); 44--48 (Fig.~3b) & 43 & 42--44 in each fold \\
\bottomrule
\end{tabular}
\end{table}

\noindent\textbf{Encoder architecture and loss reduction.} The repeated-hidden-block count is the configuration parameter \texttt{num\_layers}; input, terminal hidden and latent-projection blocks are additional, giving five linear transformations in total. Each linear transformation is followed by batch normalization. LeakyReLU (negative slope 0.1) is applied after the input and two repeated hidden blocks. The representation objective selects row-wise top-\(k\) losses separately for each head, retains all threshold ties, and averages over the selected pairs within each head before averaging across heads. HTC alignment uses element-wise MSE, averaged over both source vectors and the 256 latent coordinates separately in each direction. The shared training configuration sets $\beta_{\mathrm{align}}=0.25$ and $\eta=2$.

\noindent\textbf{Augmentation and affinity definitions.} Neighbour mixing uses a uniformly sampled neighbour from the first 120 available neighbours. The coefficient on the original cell is uniform on $[0.1,0.3]$ for CT34 and $[0.05,0.5]$ for LARRY, with independent Gaussian noise of standard deviation 0.03 and 0.01, respectively, in the encoder-input coordinates. The four head distance scales are 1, 2, 10 and 20; the rank-affinity floor is $10^{-6}$. Head coordinates use detached batch means and sample standard deviations for normalization. The output-kernel denominator excludes the cross-view matched diagonal. Matched pairs have $P_{ii}=1$ and contribute only the positive-affinity term. The implementation computes this term separately and evaluates the complementary logarithm only for off-diagonal pairs.

\noindent\textbf{Masked alignment and balance.} Each cell has two eligible children under the binary parent constraint. In reverse code-to-cell alignment, a node is matched to the nearest minibatch state assigned to its parent, even if no state selected that node in the forward pass. If no state was assigned to the parent, all masked distances for the node are infinite. In this case, the implementation selects the first latent state in minibatch order. Every node at the level contributes to the reverse mean squared error. The two directional means use $N_b d$ and $|\mathcal C^{(\ell)}|d$, respectively, where $N_b$ is the number of latent states including both views and $d=256$. With frozen latent states, their code-vector gradient coefficients are 1 and $\eta\beta_{\mathrm{align}}=0.5$. Parent-local balance uses the soft assignment formula in Methods, with $T_{\mathrm{bal}}=0.5$ for CT34 and 1.0 for LARRY. A zero minimum-parent-usage threshold disables parent-usage filtering. The first learned level contributes zero, and the level average includes this zero term. Parent-usage weights are detached, whereas the sibling split fractions remain differentiable.

\medskip
\noindent\textbf{Freezing and routing.} During HTC fitting, the encoder and visualization heads were frozen, including their evaluation-mode buffers. HTC assignments follow parent--child constraints. CT34 used hierarchical root-axis initialization; LARRY used hierarchical PCA initialization. The HTC-stage route-balance weight was 0.3, and the global-loss top-\(k\) fraction was 0.3 for CT34 and 0.05 for LARRY. The CT34 full-data display used seed 43. Fig.~3 additionally used geometric route refinement to level 11, 10 diffusion steps and root contraction of 0.75; these settings refine routes after fitting the six HTC levels. The Fig.~4 native SCLineage readout used a maximum prefix depth of 5, minimum support of 500 and parent shrinkage of 200; its common day-ordered readout used \(k=300\) and \(\beta=1\).

\medskip
\noindent\textbf{Principal baseline settings.} The CT34 structural benchmark used CellRank~2 v2.0.7, pyVIA v0.2.4 (StaVia) and Monocle3 v1.4.26. CellRank~2 used PCA64, 30 neighbours, 15 diffusion components and a PseudotimeKernel with hard thresholding and retained fraction 0.5; GPCCA was not fitted. StaVia used PCA64, 30 neighbours, memory 10 and graph pruning 0.15. Monocle3 used a five-dimensional UMAP graph with 100 neighbours and 1,200 principal-graph centres, with partitioning and loop closure disabled. The corresponding LARRY Fig.~4 baselines transferred these key configurations to the LARRY expression PCA64 input with seed 43. Native fate readouts and the Diffusion/PCA64 common-readout controls are distinguished in Methods.

\FloatBarrier
\subsubsection*{S2.3 Conditional generation settings}\label{app:S2.3}\addcontentsline{toc}{subsubsection}{S2.3 Conditional generation settings}

\begin{table}[!ht]
\centering
\small
\caption{Key settings for the source-anchored CFM models in Fig.~5. The D2 column reports the R01 configuration used in the final figure. Shared entries span the three task columns.}
\label{tab:key_generation_settings}
\renewcommand{\arraystretch}{1.11}
\sffamily
\setlength{\heavyrulewidth}{0.85pt}
\setlength{\lightrulewidth}{0.4pt}
\setlength{\belowrulesep}{0.42ex}
\setlength{\aboverulesep}{0.42ex}
\begin{tabular}{@{}>{\raggedright\arraybackslash}p{0.38\linewidth}>{\centering\arraybackslash}p{0.19\linewidth}>{\centering\arraybackslash}p{0.19\linewidth}>{\centering\arraybackslash}p{\dimexpr0.24\linewidth-6\tabcolsep\relax}@{}}
\toprule
\textbf{Setting} & \textbf{D4 interpolation} & \textbf{D6 forward} & \textbf{D2 backward (R01)} \\
\midrule
Training transport orientation & D2\(\rightarrow\)D6 & D2\(\rightarrow\)D4 & D6\(\rightarrow\)D4 \\
Query integration endpoint \(\tau\) & 0.5 & 2 & 2 \\
OT path-cost weight \(\lambda\) & 1 & 1 & 0 \\
Heun integration steps & 32 & 128 & 128 \\
\midrule
Generated state dimensions & \multicolumn{3}{c}{64 (training-fitted PCA coordinates)} \\
Path conditioning & \multicolumn{3}{c}{8 levels; 32 embedding dimensions per level} \\
Velocity network & \multicolumn{3}{c}{Width 256; 4 LayerNorm/FiLM residual blocks} \\
Final generator epochs & \multicolumn{3}{c}{200} \\
Optimizer / learning rate & \multicolumn{3}{c}{AdamW / \(10^{-3}\)} \\
Weight decay / batch size & \multicolumn{3}{c}{\(10^{-5}\) / 256} \\
Bridge and initial noise \(\sigma\) & \multicolumn{3}{c}{0.05 in standardized PCA coordinates} \\
Sinkhorn regularization / iterations & \multicolumn{3}{c}{0.05 / 100} \\
Exponential moving average & \multicolumn{3}{c}{0.995; final EMA weights used for sampling} \\
Seeds / generated cells & \multicolumn{3}{c}{42--44 / 4,000 cells per task and seed} \\
\bottomrule
\end{tabular}
\end{table}

\noindent\textbf{Frozen components and output transformation.} The fold-specific feature selection, gene scaling, PCA, encoder and HTC were fixed before CFM fitting; CFM training updated only the velocity network and its path embeddings. Sampling used 64 Heun steps per unit of integration time. Generated states were inverse-transformed through PCA and gene scaling to logCP10K expression and clipped to \([0,\log(10001)]\); PCA-space evaluations reprojected the clipped expression using the same frozen transformations. R01 uses path-conditioned network inputs with an OT path-cost weight of zero. The requested biological day controls integration endpoint $\tau$ (Fig.~\ref{fig:concept}c); the network has no separate biological-day embedding. Section S2.1 specifies the D4/D6 selection and evaluation protocols.

\medskip
\noindent\textbf{Generation baseline configurations.} TIGON used the upstream UOT model (commit \texttt{1ed92cf}), 8 training-fitted principal components, four tanh layers of width 16, 100 samples per iteration, 5,000 iterations and a learning rate of 0.003. The eight-component representation enabled expression reconstruction for evaluation. scDiffEq v1.1.4 used its PotentialSDE implementation with 64 training-fitted principal components, 2,500 epochs, a batch size of 2,048 and a learning rate of 0.0001. For D2 backward prediction, the dynamics were fitted from D6 to D4 and extrapolated to D2. Both baselines used the same seeded source-cell indices. SCLineage sampled from its frozen transport-based source distribution on the same source day. Temporal folds, gene sets, generated-cell counts, held-out references and evaluation criteria were matched across methods.

\paragraph{Settings for the additional generation experiments.}
Both additional experiments used the main benchmark's OT-CFM architecture and original configuration across all three model seeds (42--44). We trained SCLineage for 200 generator epochs with learning rate $10^{-3}$ and noise scale 0.05. The velocity network had width 256 and four blocks and was trained with AdamW (weight decay $10^{-5}$), batch size up to 256, gradient clipping at norm 1 and exponential moving average decay 0.995. OT used regularization 0.05 and 100 Sinkhorn iterations. The representation and hierarchy were frozen during generator fitting. These settings were used for Supplementary Fig.~\ref{fig:supp_generation_extensions}; the original Fig.~\ref{fig:route_generation} benchmark settings remain as listed above. Baseline adapters and fixed configurations were retained from the main generation comparison.

\FloatBarrier

\subsubsection*{S2.4 Implementation and evaluation details}\label{app:S2.4}\addcontentsline{toc}{subsubsection}{S2.4 Implementation and evaluation details}

\paragraph{Representation and generation.}
Before ranking cross-view expression distances, we applied a positive floor and reset the matched diagonal to zero. Ties followed the sorting order. Rank targets, selection thresholds and masks were held fixed during differentiation. The head standardization added $10^{-8}$ to the sample standard deviation. For generation, the per-component standard deviation in the PCA transformation had a floor of $10^{-6}$. The distance scale in the coupling cost was the median squared cross-endpoint distance above $10^{-12}$, with a fallback of 1. Source--target pairs were sampled after nonnegative marginal correction. When a queried source had no supported bank entries, the sampler drew paths from entries for its eight nearest supported source cells. The queried source itself supplied the initial state. Heun integration used $\lceil64|\tau|\rceil$ steps, with noise only at initialization. After inversion to gene space, expression was clipped to $[0,\log(10001)]$ and reprojected for PCA-space scoring.

\paragraph{CT34 and clonal fate readouts.}
Both temporal correlations in the 10,000-cell comparison used the harmonized time readout. The three CellRank~2 records and the three Monocle3 records gave identical scores within each method. For StaVia, sample standard deviations were 0.000515 for adjusted Rand index and 0.000190 for NMI, and zero for the three other scores. The terminal-ancestry skeleton used 29,612 cells at seed 44. In the full-data clustering comparison, both $k$-means methods used three initializations at each resolution and HTC contributed one value per fitted level. For conditional D4 neutrophil bias, 285 clones lacked observed neutrophil or monocyte descendants and a further 21 had no predicted mass for either fate under Monocle3. For the common ten-fate readout, empirical precision was averaged over fates at shared recall values.

\paragraph{Population scoring.}
For each seed, 4,000 generated cells and all observed target cells supplied the mean expression profiles. We computed Pearson correlations before applying square-root spacing to the display axes. For each distance estimate, five resamples each contained 500 generated and 500 observed cells. Sliced Wasserstein distance used 128 fixed directions. Gaussian-kernel discrepancy was the square root of the biased empirical squared maximum mean discrepancy, with a bandwidth estimated from training data. Coverage and precision used the fifth-neighbour radius. For LARRY, each of three repetitions contributed its mean over five resamples. The no-path and leaf-only ablations used one model seed per repetition; the full-path estimates used the D6 population benchmark. For the pancreas, all four metrics were summarized across the three model seeds. Marker programmes were restricted to available evaluation genes, which excluded \textit{Ly6g}. For the source-state diagnostics, the three stages shared source draws and resampled indices. Pairing diagnostics used five batches of 256 source and 256 target cells per repetition, with cost reductions calculated within batch.

\paragraph{Display and controlled comparisons.}
The common display map used 2,949 observed cells, 697 shared genes, 30 principal components and UMAP with 30 neighbours, minimum distance 0.35, cosine distance and seed 42. Each row of Fig.~\ref{fig:route_generation}b shows 500 observed D6 cells of the indicated fate and 500 predictions per method from the same 30 D2 cells. Figure~\ref{fig:path_interventions}a,b uses the same display map for the paired comparisons described in Section~\hyperref[app:S3.16]{S3.16}. In the matched-population OT-CFM comparison, the path embeddings were zeroed and the path-cost weight was zero. Uniform source draws with replacement supplied 4,000 cells per task and seed. In the paired switching experiment, an eligible D4 path contained at least 20 cells, of which at least 60\% carried the requested annotation. We chose the path with the most cells of the requested fate, resolving ties by annotation fraction and then by path identifier. The same path served every source cell under both pairing rules. The fixed multinomial logistic classifier used 11 classes and standardized coordinates from 19,547 D2 and D4 cells, with L2 regularization ($C=1$). The three-class source-clone readout used the same regularization and was fitted on mature D6 cells from development clones.

\paragraph{Paired uncertainty estimates.}
Native-readout fate errors used 20,000 paired clone-bootstrap draws. For the shared readout, 619 of 1,000 draws at D2 and 634 at D4 contained positive and negative clones for every fate. We computed the difference in macro average precision within each retained draw. Source-clone generation and paired switching each used 2,000 paired clone-bootstrap draws. The generation shuffle used 1,000 permutations per seed, moving whole fate vectors among clones without fixed points.

\clearpage
\subsubsection*{S2.5 When can related branches share velocity estimates?}\label{app:S2.5}\addcontentsline{toc}{subsubsection}{S2.5 When can related branches share velocity estimates?}

A leaf in a fixed HTC identifies its entire path. Why, then, might a generator benefit from receiving all the codes on that path? We first describe how observations from different leaves update a common part of the velocity network. We then derive the estimation error in a simplified model in which the strength of sharing can be varied explicitly.

\paragraph{Shared inputs in the velocity network.}
Write $h=(h_1,\ldots,h_L)$ for the target path, $e_\ell(h_\ell)$ for the embedding of its node at level $\ell$ and $x$ for the current state in PCA space. The network projects the concatenated embeddings with a single affine map. Partitioning its weight matrix into blocks $W_\ell$ gives the context at bridge time $t$,
\begin{equation}\label{eq:share-context}
 c_h(t)=p(t,1-t,t(1-t))+b+\sum_{\ell=1}^L W_\ell e_\ell(h_\ell),
\end{equation}
where $p$ is the time network and $b$ is the projection bias. Each residual block $k$ uses feature-wise linear modulation (FiLM)~\cite{perez2018film}. With shift $\beta_k$ and scale adjustment $\gamma_k$ given by an affine map of $c_h(t)$, the block updates its hidden state $z_k$ as
\begin{equation}\label{eq:share-film}
 z_{k+1}=z_k+2^{-1/2}F_k\big((1+\gamma_k)\odot {\rm LayerNorm}(z_k)+\beta_k\big).
\end{equation}
Here $F_k$ is the nonlinear part of the block and $\odot$ denotes componentwise multiplication. If two paths agree through level $r$, their training examples contribute gradients to the same embedding entries through that level. The leaf-only variant masks the first $L-1$ embeddings. Both variants share the rest of the network across leaves.

For fixed network weights, let $V_r(x,t;h_{1:r})$ denote the output with embeddings beyond level $r$ set to zero. The full velocity has the exact expansion
\begin{equation}\label{eq:share-telescope}
 v_\theta(x,t,h)=V_0(x,t)+\sum_{r=1}^{L}\underbrace{\big[V_r(x,t;h_{1:r})-V_{r-1}(x,t;h_{1:r-1})\big]}_{\Delta V_{h_{1:r}}(x,t)} .
\end{equation}
The sum telescopes. Each increment is shared by paths with that prefix and may depend on all earlier codes. The expansion allows nonlinear interactions. $V_0$ is a masked evaluation of the same network and can differ from a model trained without a path.

Sharing an embedding need not improve both predictions. Let $g_i$ and $g_j$ denote the gradients of two examples' losses with respect to a common embedding. A step of size $\xi$ along $-g_i$, holding all other parameters fixed, changes the second loss by $-\xi g_j^\top g_i+o(\xi)$. A positive inner product favours transfer through this entry. For different leaves, their leaf embeddings provide no such direct interaction. This first-order statement concerns a single parameter update.

\paragraph{A local model of partial pooling.}
Fix the hierarchy, the endpoint pairing rule and $(x,t)$. For each leaf $j$, let $\mu_j$ be the conditional mean of the flow-matching target $Y=\mathbf y_{\rm tgt}-\mathbf y_{\rm src}$ at this state and time. Suppose that we observe $n_j>0$ independent targets $Y_{ji}=\mu_j+\varepsilon_{ji}$ per leaf, with errors independent across leaves, $\mathbb E\varepsilon_{ji}=0$ and $\mathbb E\|\varepsilon_{ji}\|^2=\nu^2>0$. The counts describe independent local observations. Repeated draws of a training pair need not supply independent information.

Consider leaves $G$ sharing a prefix. Write $\bar Y_j$ for each sample mean and $\bar Y_G=\sum_{j\in G}n_j\bar Y_j/\sum_{j\in G}n_j$. To model sharing~\cite{gelman2006multilevel}, fit a common velocity $a$ and deviations $d_j$ by minimizing
\begin{equation}\label{eq:share-objective}
 \sum_{j\in G} n_j\big(\|\bar Y_j-a-d_j\|^2+\rho\|d_j\|^2\big),\qquad \rho>0 .
\end{equation}
Differentiation gives $d_j=(\bar Y_j-a)/(1+\rho)$ and $\sum_j n_j(\bar Y_j-a-d_j)=0$, hence $a=\bar Y_G$. The fitted velocity at leaf $h$ is
\begin{equation}\label{eq:share-est}
 \widehat\mu_h=(1-\eta)\bar Y_h+\eta\bar Y_G,\qquad \eta=\rho/(1+\rho).
\end{equation}
The limits $\eta=0$ and $1$ give separate estimates and complete pooling. The shared term represents the prefix and the deviation represents the effect of the remaining codes. The penalty is a device for studying this distinction. SCLineage fits its network with the flow-matching loss.

\clearpage
\noindent\textbf{Estimation error for a target leaf.}
Let $n=n_h$, let $m>0$ count the observations in $G$ outside $h$, and write $\bar Y_{-h}$ for their pooled mean. Define $w=m/(n+m)$ and $\delta=\mathbb E\bar Y_{-h}-\mu_h$. Thus $\delta$ measures the difference between the mean velocity of the other leaves and that of the target leaf. The excess squared prediction error on a new independent target at $h$, relative to the conditional mean, is $R_\eta=\mathbb E\|\widehat\mu_h-\mu_h\|^2$.

\paragraph{Variance and bias.}
Because the pooled mean includes the target leaf, it is correlated with $\bar Y_h$. Substituting $\bar Y_G=(1-w)\bar Y_h+w\bar Y_{-h}$ separates the two independent sample means. The bias is $\eta w\delta$, and the centred errors have zero expected inner product. Consequently,
\begin{equation}\label{eq:share-risk}
 \begin{aligned}
 R_\eta
 &= (1-\eta w)^2\frac{\nu^2}{n}+(\eta w)^2\frac{\nu^2}{m}
       +\eta^2 w^2\|\delta\|^2\\
 &=\frac{\nu^2}{n}-(2\eta-\eta^2)w\frac{\nu^2}{n}
       +\eta^2 w^2\|\delta\|^2 .
 \end{aligned}
\end{equation}
For $0<\eta\leq 1$ the variance decreases. If the leaves have the same mean velocity, complete pooling reduces risk from $\nu^2/n$ to $\nu^2/(n+m)$. More generally, $R_\eta<R_0$ precisely when
\begin{equation}\label{eq:share-cutoff}
 \|\delta\|^2 < \frac{2-\eta}{\eta}\,\nu^2\left(\frac{1}{n}+\frac{1}{m}\right).
\end{equation}

\paragraph{When does a rare branch benefit most?}
The risk is a convex quadratic in $\eta$. Setting its derivative to zero and substituting the minimizer gives
\begin{equation}\label{eq:share-gain}
 \eta_*=\frac{1}{1+nw\|\delta\|^2/\nu^2},
 \qquad
 \frac{R_0-R_{\eta_*}}{R_0}
 =\frac{1}{1+n/m+n\|\delta\|^2/\nu^2}.
\end{equation}
For fixed $m$, $\delta$ and $\nu^2$, the largest attainable relative reduction is greater at smaller $n$. This is an oracle comparison because $\delta$ is unknown. For fixed positive $\eta$ the same ordering holds when $n\leq m$ since $w$ decreases and $nw^2$ is non-decreasing in $n$ over this range. The size of the neighbouring pool matters. If all counts fall in the same proportion and $\delta=0$, the relative gain stays constant.

\paragraph{Choice of hierarchy.}
Reassigning leaves to prefixes at fixed $n$, $m$ and $\eta$ changes risk by $\eta^2w^2(\|\delta_{\rm new}\|^2-\|\delta_{\rm old}\|^2)$. A grouping that brings together dissimilar velocities can therefore perform worse than separate estimation if the mismatch exceeds the threshold in equation~\eqref{eq:share-cutoff}. A change of node names alone leaves the groups unchanged.

For a single choice of prefix, equation~\eqref{eq:share-gain} gives a design criterion. Let $m_r$ and $\delta_r$ denote the size and mismatch of the other leaves sharing a prefix of length $r$. At fixed $n$ and $\nu^2$, the prefix with the largest attainable relative gain minimizes
\begin{equation}\label{eq:share-design}
 \frac{1}{m_r}+\frac{\|\delta_r\|^2}{\nu^2},\qquad m_r>0 .
\end{equation}
A shorter prefix includes more observations. It is preferable only if the reduction in the first term outweighs any increase in the second. Estimating this criterion would require data independent of the final evaluation.

For nested prefix groups $G_r$ containing $h$, let $N_r=\sum_{j\in G_r}n_j$. A fixed convex combination $\sum_r\alpha_r\bar Y_{G_r}$ gives leaf $j$ weight $q_j=\sum_{r:j\in G_r}\alpha_r n_j/N_r$. Collecting terms by leaf before taking the expectation accounts for reuse of observations across levels. The risk is
\begin{equation}\label{eq:share-nested}
 \nu^2\sum_j q_j^2/n_j+\left\|\sum_j q_j(\mu_j-\mu_h)\right\|^2 .
\end{equation}

\paragraph{Implications for prediction.}
Holding the hierarchy-aware OT coupling fixed directly tests whether the full path improves prediction over the leaf code alone (Fig.~\ref{fig:route_generation}c and Supplementary Fig.~\ref{fig:supp_path_ablation}). The full path increased coverage and precision and reduced the discrepancy between generated and observed D6 populations. These population metrics measure the benefit of path conditioning.

Two further tests could distinguish the mechanisms in equation~\eqref{eq:share-risk}. Stratifying held-out flow-matching errors by the local training count for each leaf would test the predicted dependence on sample size. Randomly reassigning leaves to prefixes while matching group sizes and refitting the generator with the same training pairs would test how the hierarchy affects local velocity errors. Section~\hyperref[app:S3.10]{S3.10} examines the effect of reassigning prefixes on D6 predictions. The analysis quantifies error in local velocity estimates. How this error accumulates over a predicted trajectory remains an open question.
\clearpage

\subsection*{S3 Supplementary results}\label{app:S3}\addcontentsline{toc}{subsection}{S3 Supplementary results}

Figs.~\ref{fig_benchmark}--\ref{fig:path_interventions} evaluate continuous cell states, lineage structure, clonal fates and conditional generation. Repeated model fits measure technical variation in CT34 scores and generation distances. Population precision and recall are summarized over three repetitions. In the barcode-based fate analysis, each clone contributes one observation.

\subsubsection*{S3.1 CT34 multiscale organization and developmental ordering}\label{app:S3.1}\addcontentsline{toc}{subsubsection}{S3.1 CT34 multiscale organization and developmental ordering}

CT34 contains 100,000 cells, 34 reference states, 33 directed reference edges and 20 terminal states. HTC resolved nested groups, and distances in the continuous representation retained within-lineage temporal order. In five fits to 80,000 training cells, agreement with the reference states in 20,000 held-out cells increased from coarse to intermediate-fine HTC resolutions (Supplementary Fig.~\ref{fig:supp_ct34_benchmarks}a).

We measured temporal ordering on the frozen representation-based neighbour graph independently of HTC routing. Averaging the within-lineage Spearman correlation between graph distance and reference time across all 20 terminal lineages gave $0.707\pm0.005$ (mean and sample SD across five seeds). In the illustrated fit, the root-to-S31, root-to-S32 and root-to-S16 routes contained 4,811, 4,721 and 4,245 cells and had correlations of 0.875, 0.864 and 0.855, respectively (Fig.~\ref{fig_benchmark}e).

\FloatBarrier
\subsubsection*{S3.2 CT34 lineage topology and ancestry}\label{app:S3.2}\addcontentsline{toc}{subsubsection}{S3.2 CT34 lineage topology and ancestry}

Across five CT34 fits, SCLineage had the highest mean scores for branch localization, directed edges, rooted ancestry and path-time ordering (Supplementary Fig.~\ref{fig:supp_ct34_benchmarks}b,c). Its mean F1 exceeded that of the best baseline for each structural metric by 0.267 for branch localization, 0.114 for directed edges and 0.066 for rooted ancestry.

In the seed-44 fit, the inferred graph contained 14 extra or reversed connections for SCLineage and 39 for StaVia, a 64.1\% reduction. The corresponding directed-edge F1 scores were 0.657 and 0.515. In the two selected local regions, SCLineage also recovered all five complete reference state sequences (Supplementary Fig.~\ref{fig:supp_ct34_benchmarks}d).

For 185 of the 190 terminal pairs, the inferred last common ancestor subtended the same group of terminal states as the reference ancestor. The remaining five pairs had compatible binary refinements. The seed-44 skeleton retained all 13 non-trivial reference ancestor groups (Supplementary Fig.~\ref{fig:supp_fig3_routes_ancestry}b).

\FloatBarrier
\subsubsection*{S3.3 LARRY barcode-supported fate inference}\label{app:S3.3}\addcontentsline{toc}{subsubsection}{S3.3 LARRY barcode-supported fate inference}

The LARRY analysis included 49,116 cells from D2, D4 and D6 and ten mature D6 fates. For native D4-to-D6 readouts, SCLineage had the lowest mean error in the neutrophil, monocyte and other-fate distribution (978 test clones) and in conditional neutrophil bias (672 test clones evaluable by every method). Relative to the lowest baseline error for each outcome, the reductions were 12.4\% and 17.6\%, respectively (Supplementary Fig.~\ref{fig:supp_clonal_benchmarks}a). All six baseline-minus-SCLineage differences had paired 95\% confidence intervals above zero (20,000 bootstrap resamples of clones, Supplementary Fig.~\ref{fig:supp_fig4_paired}).

Under the common day-ordered readout, SCLineage had the highest macro AUROC and macro average precision across the ten fates on both source days. Fig.~\ref{fig:clonal_validation}e shows the corresponding precision--recall curves, and Supplementary Fig.~\ref{fig:supp_clonal_benchmarks}b gives the cohort-level estimates for both metrics.

For the two retrospectively selected clones in Fig.~\ref{fig:clonal_validation}b,c, SCLineage assigned 95.6\% probability to the observed neutrophil fate of clone 4123 and 78.0\% to the observed monocyte fate of clone 802. The highest baseline probabilities for these fates were 26.1\% and 56.3\%, respectively.

\subsubsection*{S3.4 LARRY held-out-day population generation}\label{app:S3.4}\addcontentsline{toc}{subsubsection}{S3.4 LARRY held-out-day population generation}

All methods were evaluated against the same held-out reference population in each task (14,962 D4 cells, 29,569 D6 cells or 4,585 D2 cells). Supplementary Fig.~\ref{fig:supp_generation_benchmarks} gives the means and sample SDs underlying Fig.~\ref{fig:route_generation}f.

SCLineage had the best mean in ten of the 12 task--metric combinations and the second-best mean in the other two. Its kNN recall exceeded the higher of the two baseline means by 9.72 percentage points for D4, 30.21 for D6 and 45.95 for D2. It also had the lowest mean RBF-MMD on all three days. For D6 forward prediction, scDiffEq had the highest mean Pearson $R$ and lowest mean SWD.

\FloatBarrier
\subsubsection*{S3.5 Ablation of hierarchical path conditioning}\label{app:S3.5}\addcontentsline{toc}{subsubsection}{S3.5 Ablation of hierarchical path conditioning}

We varied the input to the velocity network (no path, HTC leaf only or full path) while holding the hierarchy-aware OT coupling, cost function and path-cost weight fixed. In D6 forward prediction, mean RBF-MMD was 0.2111 with no path, 0.1607 with the leaf alone and 0.1392 with the full path. The full path also had the lowest mean SWD. Across the three repetitions of cell resampling, the full path had the highest mean kNN precision and recall. Mean recall was 0.7261 with the full path, 0.6239 with the leaf alone and 0.4496 without path input. Fig.~\ref{fig:route_generation}c shows three of these metrics, and Supplementary Fig.~\ref{fig:supp_path_ablation} shows all four.

\FloatBarrier
\subsubsection*{S3.6 Clonal fidelity and pancreatic population generation}\label{app:S3.6}\addcontentsline{toc}{subsubsection}{S3.6 Clonal fidelity and pancreatic population generation}

Supplementary Fig.~\ref{fig:supp_generation_extensions} compares predicted D6 fates with the observed descendants of individual LARRY clones (a) and compares a predicted pancreatic population with observed E15.5 cells (b).

For the LARRY clones, mean total-variation error was lower for SCLineage than for TIGON by 0.07037 and for scDiffEq by 0.01108. Reassigning SCLineage prediction vectors among clones raised mean error from 0.44094 to 0.63703, a difference of 0.19609 (Fig.~\ref{fig:route_generation}d). For pancreatic prediction (Fig.~\ref{fig:path_interventions}g), SCLineage had the highest kNN recall in each of the three seeds and the lowest mean RBF-MMD across seeds.

\FloatBarrier
\FloatBarrier
\subsubsection*{S3.7 Distributional precision and recall}\label{app:S3.7}\addcontentsline{toc}{subsubsection}{S3.7 Distributional precision and recall}

For each of three repetitions, we averaged precision and recall over five resamples of 500 generated and 500 observed cells. Supplementary Fig.~\ref{fig:updated_quality}a,b gives the mean across repetitions in percent and the sample standard deviation (SD) in percentage points. Figs.~\ref{fig:route_generation}f and \ref{fig:path_interventions}g give LARRY recall as a percentage. Supplementary Fig.~\ref{fig:supp_generation_benchmarks}d gives the corresponding fractions.

\FloatBarrier
\subsubsection*{S3.8 Cell composition and gene programmes}\label{app:S3.8}\addcontentsline{toc}{subsubsection}{S3.8 Cell composition and gene programmes}

In each repetition, we averaged the common readout's probabilities across 4,000 generated cells to estimate the proportions of 12 cell types. We compared the predicted proportions with two references from the same observed cells, one based on annotations and one on the common readout. Total-variation distance (TV) is half the sum of the absolute differences between class proportions on the 0--1 scale. For the predefined progenitor, monocyte and neutrophil gene programmes, we measured absolute differences in mean programme score and the first Wasserstein distance (W1) between score distributions. The common evaluation gene set excluded \textit{Ly6g}. We averaged the three programme-specific values with equal weights within each repetition before summarizing across repetitions (Supplementary Fig.~\ref{fig:updated_quality}c--f).

\FloatBarrier
\subsubsection*{S3.9 Query states before and after transport}\label{app:S3.9}\addcontentsline{toc}{subsubsection}{S3.9 Query states before and after transport}

For each held-out day we compared the same source draws, decoded initial states and generated profiles with the observed target population. Relative to both earlier stages, the generated profiles had a higher mean gene-expression correlation and lower mean SWD and RBF-MMD in all three tasks (Supplementary Fig.~\ref{fig:updated_transport}a--c). The corresponding nearest-neighbour precision and recall estimates are in \path{source_data_additional.csv}.

\FloatBarrier
\subsubsection*{S3.10 Training pairs and branch requests}\label{app:S3.10}\addcontentsline{toc}{subsubsection}{S3.10 Training pairs and branch requests}

We compared independent uniform pairing with optimal transport (OT) in five $256\times256$ batches per repetition. The path-cost weight was 1 for D4 and D6 and 0 for D2. All tasks retained the path input to the velocity network. Averaging relative cost reductions within each repetition and then across three repetitions gave $23.50\pm3.14$\% for D4, $26.81\pm3.03$\% for D6 and $30.04\pm5.32$\% for D2 (mean $\pm$ sample SD in percentage points). OT reduced path distance even for D2 (Supplementary Fig.~\ref{fig:updated_transport}d,e).

We next held the hierarchy-aware D2--D4 pairs, initialization and noise fixed within each seed and varied only the path input. We permuted intact seven-level prefixes among D4 leaves, preserving leaf identity and using eight 32-dimensional embeddings in both conditions. We masked each active level independently with probability $p$ during training and restored all levels at prediction. The probability of losing all active levels was $p$ for the leaf alone and $p^8$ for either full-length input. This analysis used 80 epochs, an AdamW learning rate of $3\times10^{-4}$ and noise scale 0.23, compared with 200 epochs, $10^{-3}$ and 0.05 in the main benchmark.

At all 11 masking rates, the model followed both branch requests more often with the learned paths than with permuted paths in each of the three training seeds. The mean difference in paired success rose from 5.0 percentage points without masking to 37.1 percentage points at 90\% masking (Supplementary Fig.~\ref{fig:updated_transport}f,g).

\FloatBarrier
\subsubsection*{S3.11 Held-out and full-data clustering comparisons}\label{app:S3.11}\addcontentsline{toc}{subsubsection}{S3.11 Held-out and full-data clustering comparisons}

At $K=16$, we compared HTC and KMeans on the same 20,000 held-out cells in a shared representation. We fitted KMeans on the 80,000 training cells and then assigned the held-out cells to clusters. Error bars show sample SDs across five encoder seeds (Supplementary Fig.~\ref{fig:updated_htc}a,b).

We also measured agreement with reference states at six resolutions using all 100,000 cells in the fixed representation from encoder seed 43. KMeans and BisectingKMeans each used three initializations per resolution (36 fits in total). Supplementary Fig.~\ref{fig:updated_htc}c,d shows the mean and sample SD across initializations at each resolution, alongside a single assignment from the frozen HTC nodes.

\FloatBarrier
\subsubsection*{S3.12 Full cell compositions and individual gene programmes}\label{app:S3.12}\addcontentsline{toc}{subsubsection}{S3.12 Full cell compositions and individual gene programmes}

Supplementary Fig.~\ref{fig:updated_biology}a reports all 12 cell classes for each sampling day. The first two rows give the annotation-based and common-readout reference compositions. Method rows give mean common-readout proportions across three repetitions, and the accompanying source data give the sample SDs. Proportions are in percent and SDs in percentage points. Panels b and c show the errors for each of the three gene programmes separately.

\FloatBarrier
\subsubsection*{S3.13 Repetition-level summary values}\label{app:S3.13}\addcontentsline{toc}{subsubsection}{S3.13 Repetition-level summary values}

In Supplementary Fig.~\ref{fig:updated_quality}c--f, open points show the three repetition-level estimates, and filled points and whiskers show their mean and sample SD. Each TV estimate uses the full cell-type composition for one repetition. Each programme estimate gives equal weight to the three programmes in that repetition. The source data list the estimates in repetition order.

\FloatBarrier
\subsubsection*{S3.14 Matched-population comparison with OT-CFM}\label{app:S3.14}\addcontentsline{toc}{subsubsection}{S3.14 Matched-population comparison with OT-CFM}

Supplementary Fig.~\ref{fig:otcfm_matched_population} compares OT-CFM and SCLineage on five metrics across three held-out days. Over three seeds, SCLineage had the better mean in all 15 task--metric comparisons. Relative to OT-CFM, precision increased by 1.59, 6.37 and 7.10 percentage points on D4, D6 and D2, respectively, and recall increased by 3.56, 12.74 and 4.52 percentage points. In the same order, relative reductions were 8.77\%, 6.42\% and 7.55\% for SWD and 7.93\%, 15.63\% and 9.59\% for MMD. Absolute increases in Pearson $R$ were 0.0024, 0.0033 and 0.0060. \path{source_data_otcfm_matched_population.csv} gives the mean, sample SD, unit and seed count for all 30 method--task--metric combinations.

\FloatBarrier
\subsubsection*{S3.15 Paired branch control}\label{app:S3.15}\addcontentsline{toc}{subsubsection}{S3.15 Paired branch control}

Supplementary Fig.~\ref{fig:branch_switching} shows how predictions for the same source cells change when we request a different fate under each of two optimal transport coupling rules. With full-path network input and hierarchy-aware OT, $98.74\pm0.47$\% of generated states were classified as neutrophils under a neutrophil request and $99.55\pm0.50$\% were classified as monocytes under a monocyte request (mean percentage $\pm$ sample SD in percentage points across three seeds). The paired switching effect was $99.02\pm0.14$ percentage points. Changing the request also redirected generated cells when OT used expression alone. \path{source_data_branch_switching.csv} reports the requested-, opposite- and other-fate percentages for all eight condition--request combinations. \path{source_data_branch_switching_paired.csv} gives the four switching estimates, their sample SDs across seeds and the paired 95\% clone-bootstrap intervals.

\FloatBarrier
\subsubsection*{S3.16 Path requests with the fitted model held fixed}\label{app:S3.16}\addcontentsline{toc}{subsubsection}{S3.16 Path requests with the fitted model held fixed}

For Fig.~\ref{fig:path_interventions}a--d, we screened the 530 D2 cells in Fig.~\ref{fig:route_generation}d separately in each fit. We retained 204, 172 and 148 cells, respectively, with direct matches to eligible paths for only one branch under the criteria in Section~S2.4. Across fits these comprised 343 distinct cells from 255 clones. Of the 140 cells with a neutrophil request and 256 with a monocyte request, 53 contributed to both directions in different fits.

We sampled from all entries in the source cell's original OT bank or in a bank reconstructed with the same batches and random draws but no path cost. For 13 of 524 source--fit pairs without direct matches in the latter bank, we pooled entries from the eight nearest represented sources. For direct requests, we supplied the representative path selected in Section~S2.4 or cycled through a random permutation of the remaining eligible paths to that branch. We matched 32 draws across conditions per source, averaged within each source and then within each fit, and weighted fits equally. We resampled the 375 original clones 2,000 times, retaining the same clone multiplicities across fits and conditions.

The mean D6 probability assigned to the requested branch was 1.69\% with the original bank, 10.21\% with expression-only matching, 99.61\% with the specified path and 98.13\% with alternative paths. The paired increase over the original bank was 97.92 percentage points (95\% clone-bootstrap interval, 97.13--98.63). The ribbons in Fig.~\ref{fig:path_interventions}a,b link the most probable classes for each draw, with equal weight per fit. Of the predictions initially classified as monocytes, 98.25\% switched to neutrophils when requested. In the reverse comparison, all predictions initially classified as neutrophils switched to monocytes.

For Fig.~\ref{fig:path_interventions}e,f, we used all 530 sources, with 32 paired draws per source for individual substitutions and the first four for each of the 256 subsets of eight levels. Only the two intact paths occurred among the D4 training cells. The 254 hybrid paths probe model sensitivity to the supplied codes.

\FloatBarrier

\clearpage
\subsection*{S4 Supplementary figures}\label{app:S4}\addcontentsline{toc}{subsection}{S4 Supplementary figures}
\par\addvspace{12pt}
\noindent\scplate[40pt]{fig:supp_fig3_routes_ancestry}{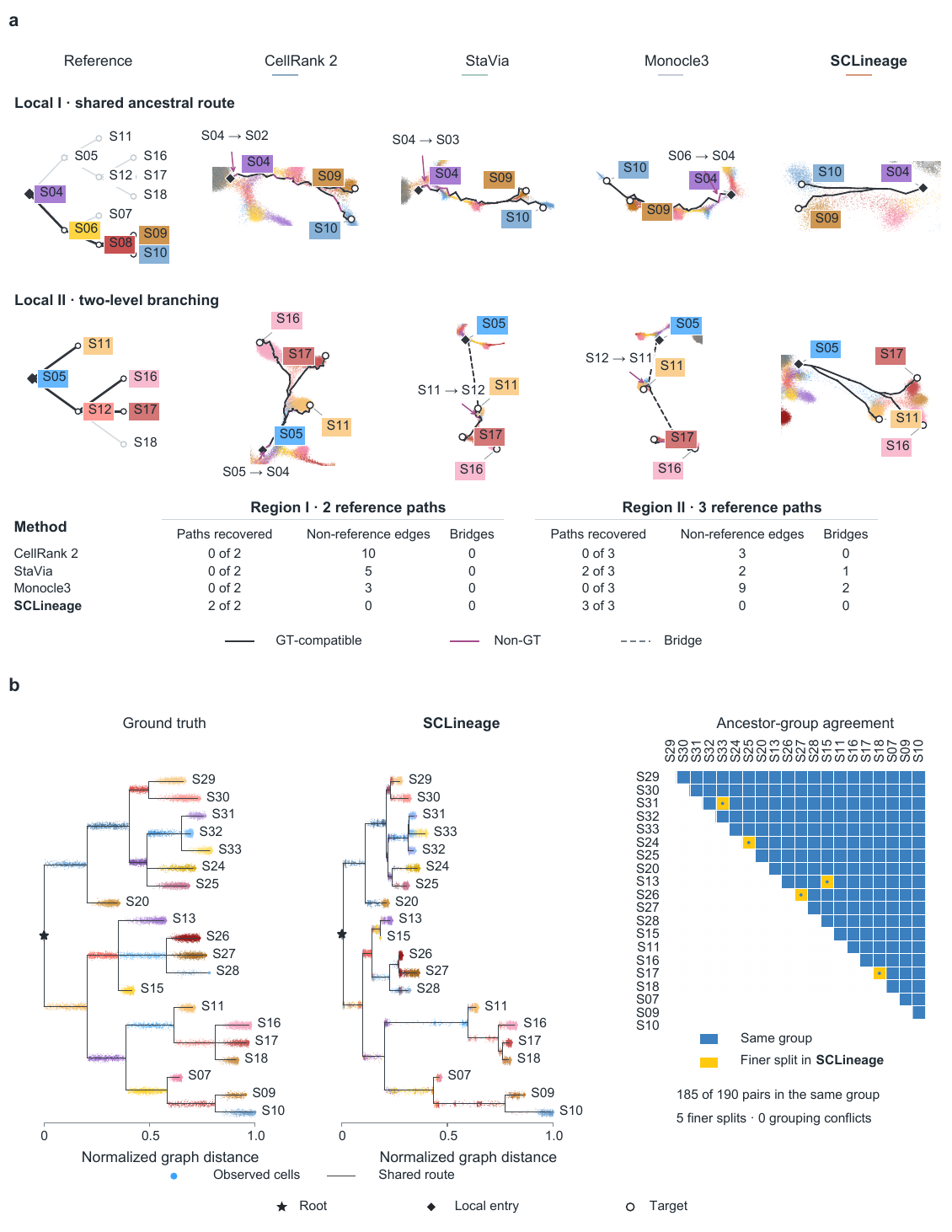}
  {Complete local route comparisons and shared terminal ancestry.}
  {\textbf{a,} Reference routes and routes inferred by four methods in two selected CT34 regions. Region I contains two reference paths and region II contains three. For each method and region, the table gives the number of complete reference state sequences recovered, the number of distinct cell-to-cell edges that cross a non-reference state transition, and the number of support-graph bridges. Charcoal and magenta segments mark reference-compatible and non-reference transitions, respectively. Dashed segments mark bridges. Supplementary Fig.~\ref{fig:supp_ct34_benchmarks}d reports the counts. \textbf{b,} Reference and SCLineage terminal-route skeletons for seed 44, constructed from the same 29,612 observed cells with one deterministic representative per terminal state. Of the 190 pairs of terminal states, 185 had identical ancestor groups and five had compatible finer splits. The inferred skeleton retained all 13 non-trivial reference ancestor groups. Horizontal axes show normalized graph distance. Fig.~\ref{fig:lineage_structure}b and Supplementary Fig.~\ref{fig:supp_ct34_benchmarks}b summarize ancestry scores across five fits.}\par

\par\addvspace{12pt}
\noindent\scplate{fig:supp_fig4_paired}{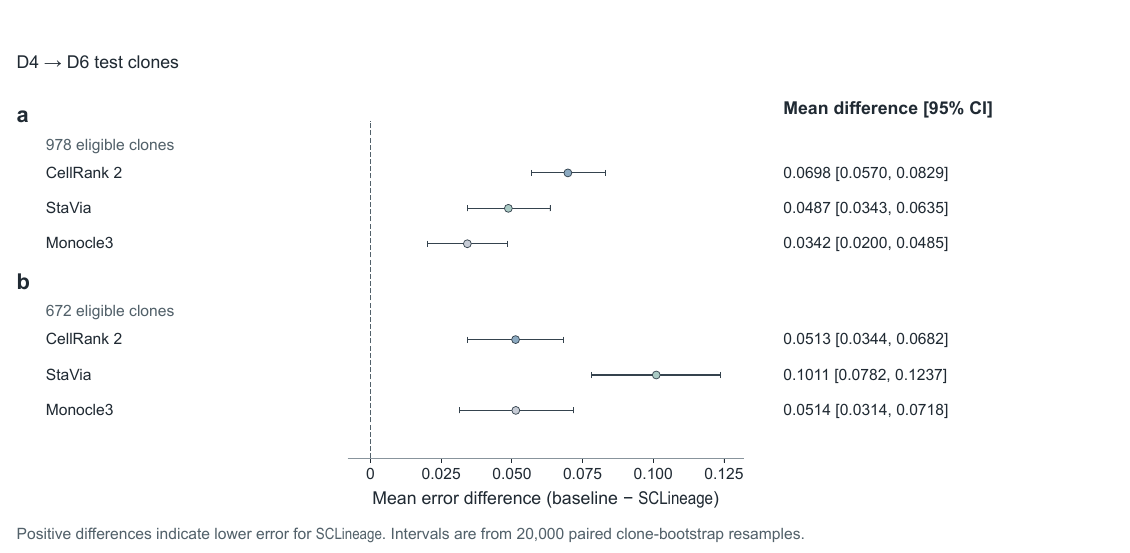}
  {Paired differences in clonal fate inference error.}
  {\textbf{a,} Total-variation error in the joint fate distribution across 978 eligible D4-to-D6 test clones. \textbf{b,} Mean absolute error in conditional neutrophil bias across the 672 clones evaluable by every method. In both panels, each point gives the difference in mean error between a baseline and SCLineage on the same clones. Positive values favour SCLineage. Whiskers show percentile 95\% confidence intervals from 20,000 paired bootstrap resamples of clones with predictions held fixed. Estimates and intervals are shown to four decimal places and are provided in \path{source_data_legacy.csv}.}\par

\par\addvspace{12pt}
\noindent\scplate{fig:supp_htc_scaffold}{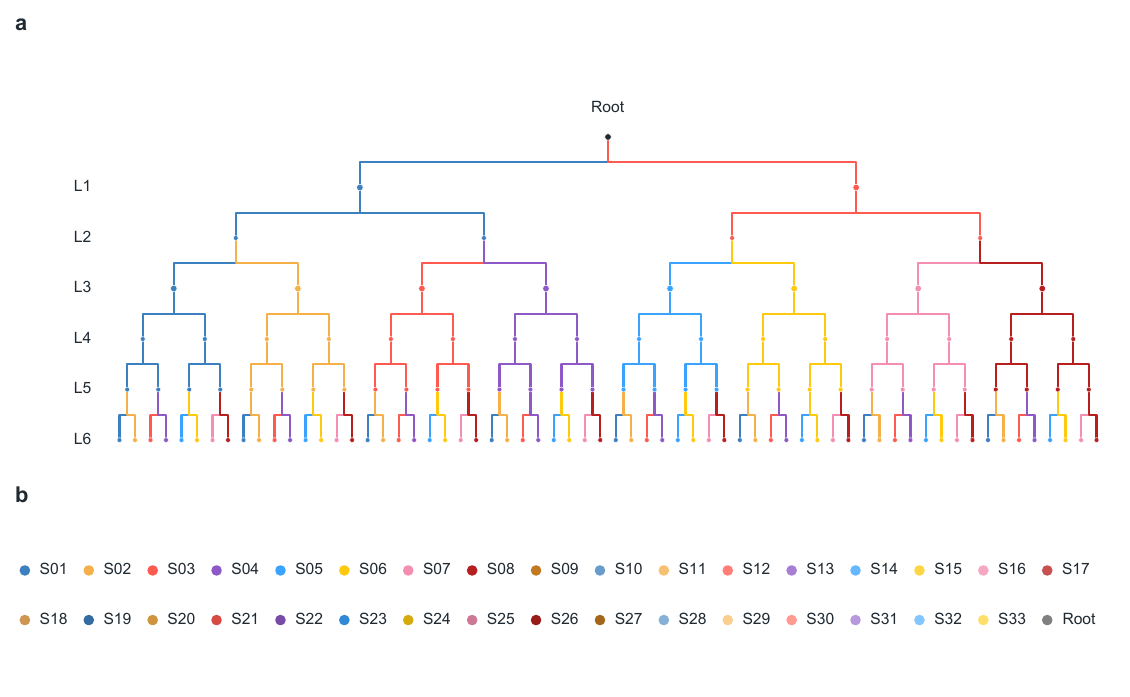}
  {Complete HTC routing scaffold and CT34 reference-state key.}
  {\textbf{a,} Six-level HTC routing scaffold for the multiscale CT34 analysis in Fig.~\ref{fig_benchmark}b,c. Edges link parent and child codes at successive levels of resolution. Colours identify HTC codes within each level. \textbf{b,} Colour key for the 34 biological reference states used throughout the CT34 benchmark.}\par

\par\addvspace{12pt}
\noindent\scplate{fig:supp_clonal_heatmap}{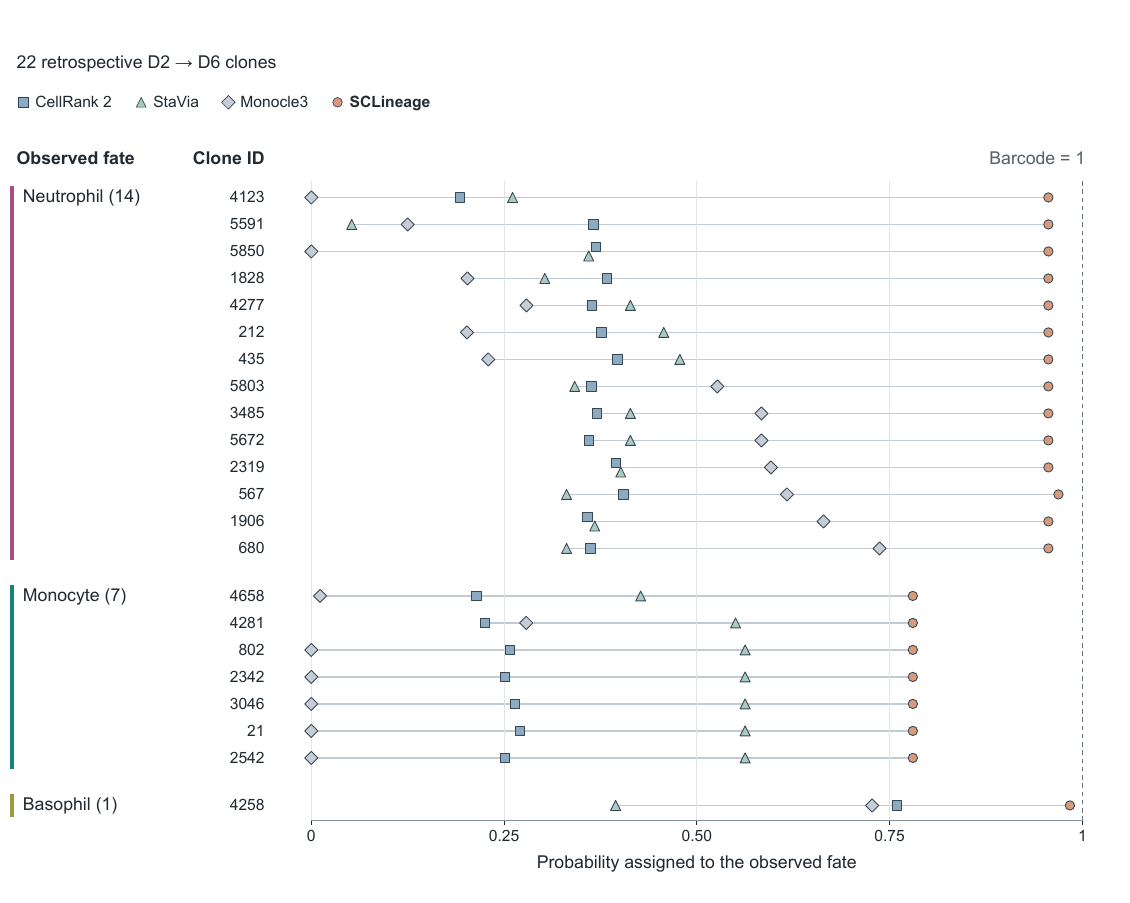}
  {Probability assigned to the observed fate of selected clones.}
  {Each row shows one of 22 retrospectively selected D2-to-D6 clones. All sampled mature descendants of a given clone shared the same fate, so the observed fraction for that fate was one (dashed line). The rows are grouped by observed fate (14 neutrophil, seven monocyte and one basophil clone). Symbols show the probabilities that CellRank 2, StaVia, Monocle3 and SCLineage assigned to that fate. The horizontal segment spans the four predictions, and symbols at similar probabilities are offset vertically. Within each group, clones are ordered by the difference between the SCLineage probability and the highest baseline probability. The 22 observed fractions and 88 method predictions are provided in \path{S4_probabilities.csv}.}\par

\par\addvspace{12pt}
\noindent\scplate{fig:updated_quality}{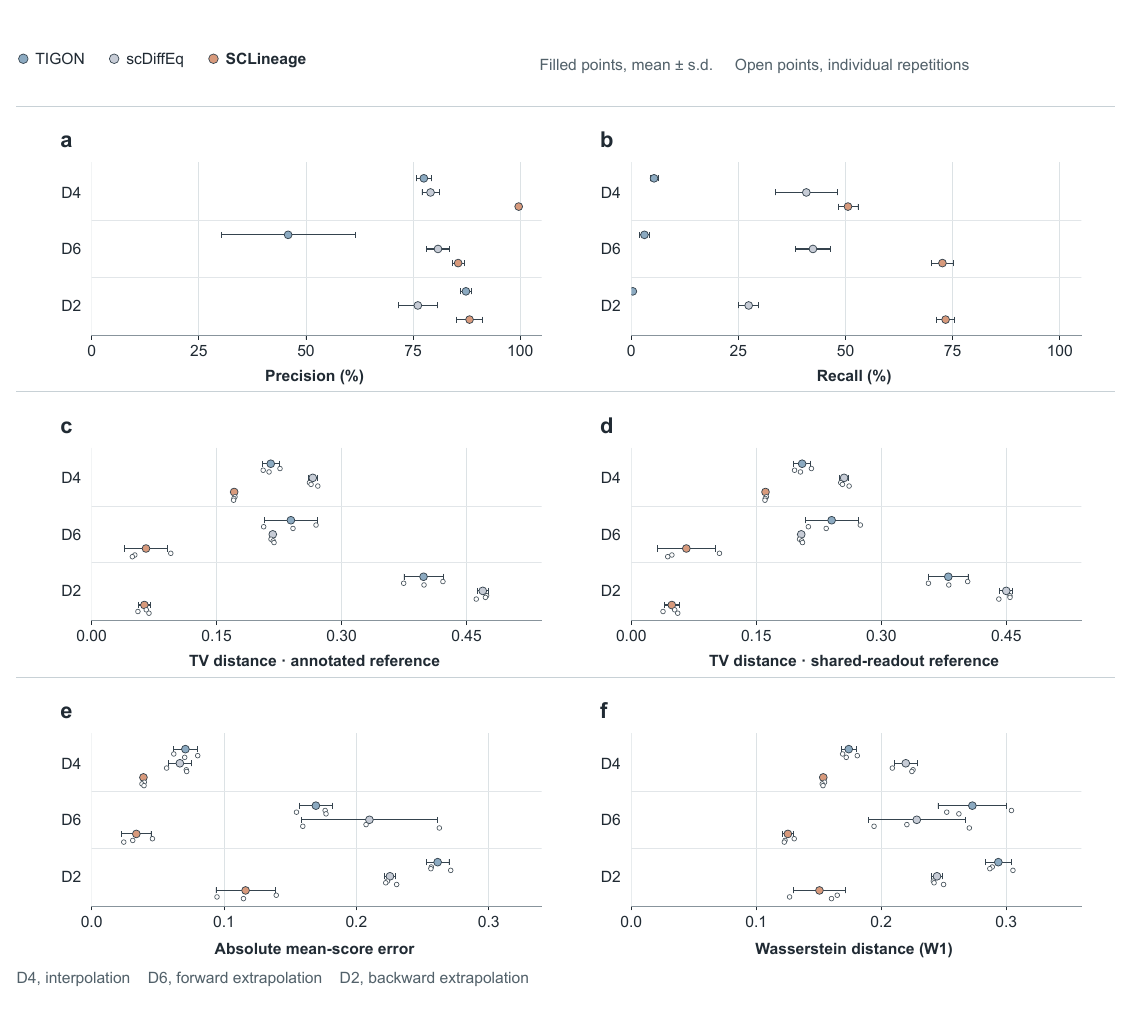}
  {Generation quality across three tasks.}
  {Within each panel, the rows show D4 interpolation, D6 forward extrapolation and D2 backward extrapolation. Methods follow the legend order within each task. \textbf{a,b,} kNN precision and recall. For each repetition, scores were averaged over five resamples of 500 generated and 500 reference cells. \textbf{c,d,} Total-variation distance between generated cell-type proportions and either the annotated reference (c) or the common-readout reference (d). \textbf{e,f,} Absolute error in mean programme score (e) and first-order Wasserstein distance (W1) between programme-score distributions (f). The progenitor, monocyte and neutrophil programmes contributed equally within each repetition. Composition and programme scores used 4,000 generated cells per repetition. All methods used the same evaluation genes, which excluded \textit{Ly6g}. Filled points show means and whiskers show sample standard deviations across three repetitions. Open points in c--f show individual repetitions. Higher values indicate better precision or recall in a,b, and lower distances or errors indicate closer agreement in c--f. For percentage scores, standard deviations are in percentage points. Total variation is measured on the 0--1 scale.}\par

\par\addvspace{12pt}
\noindent\scplate{fig:updated_transport}{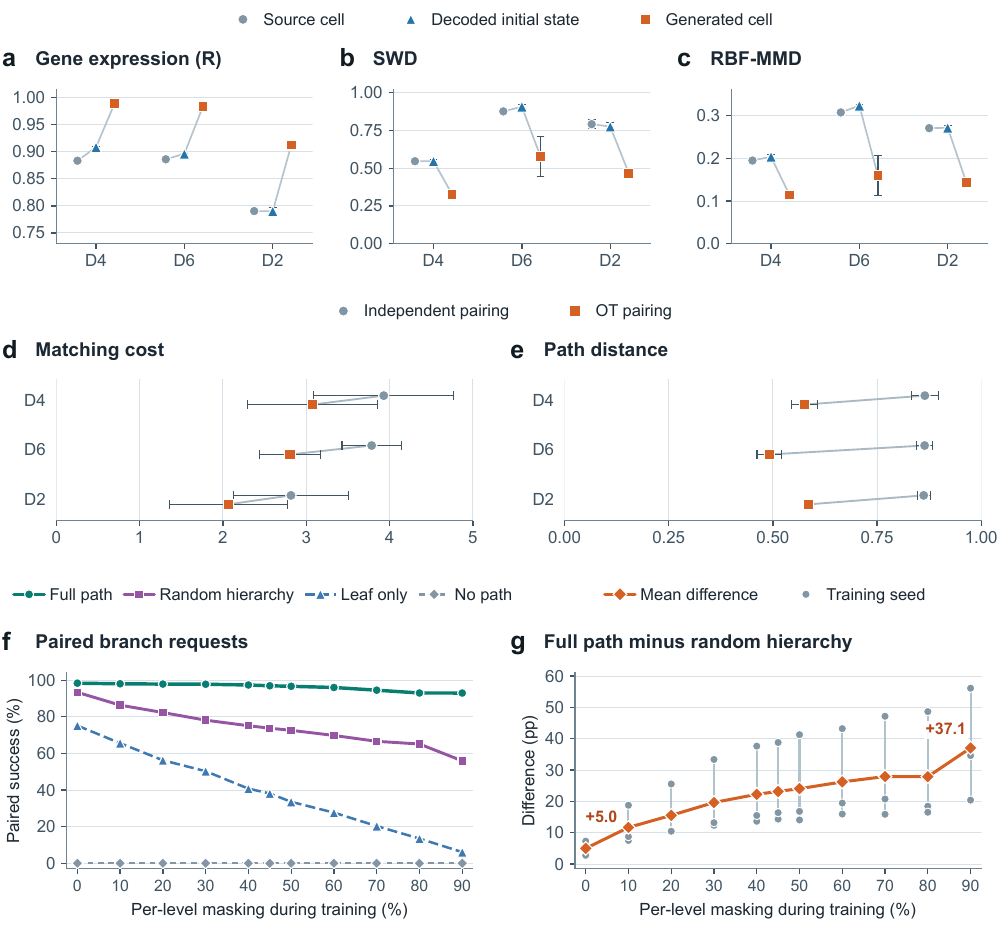}
  {Transport, endpoint pairing and responses to branch requests.}
  {\newline{}\textbf{a--c,} Agreement with the held-out population for D4 interpolation, D6 forward prediction and D2 backward reconstruction. We compared the same 4,000 source draws with the observed target at three stages, using the source profiles, the decoded noisy initial states and the generated profiles. Pearson $R$ compares mean expression across genes. Sliced Wasserstein distance (SWD) and RBF-MMD use five matched resamples of 500 cells per population per repetition.\newline{}\textbf{d,e,} Matching cost and path distance for independent and optimal-transport (OT) pairing of the same training endpoints. Points and whiskers in \textbf{a--e} show means and sample standard deviations across three repetitions.\newline{}\textbf{f,} In a separate experiment, we requested a neutrophil path and a monocyte path for each of 530 D2 cells, using the same 32 noise draws for both requests. A pair succeeded when a classifier trained on D2 and D4 assigned both D6 predictions to their respective requested branches. Without path input the predictions coincide, so paired success is zero by construction.\newline{}\textbf{g,} Difference in paired success in percentage points (pp). Grey points show individual training seeds and bars span their range. Curves in \textbf{f,g} show means across three seeds (42--44), averaging three random hierarchies within each seed. Section~\hyperref[app:S3.10]{S3.10} describes the training conditions for the paired requests.\newline\textbf{Source data.} See \path{source_data_additional.csv} for \textbf{a--e} and \path{source_data_masking.csv} for the complete measurements from the masking experiment.}\par

\par\addvspace{12pt}
\noindent\scplate{fig:updated_htc}{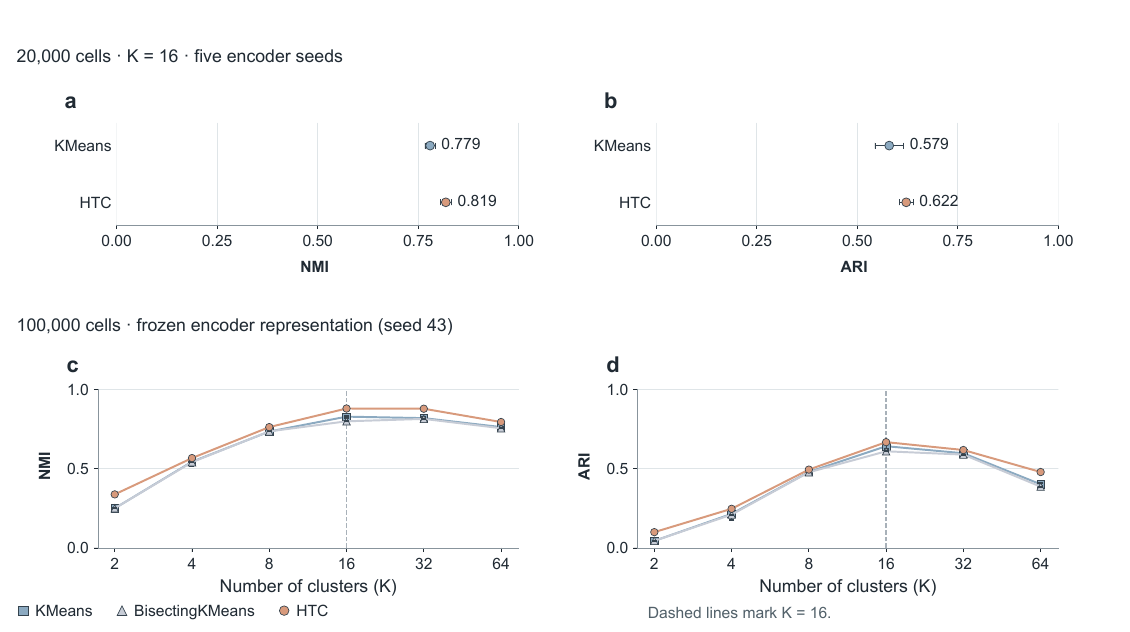}
  {HTC held-out performance and full-data resolution profiles.}
  {\textbf{a,b,} Normalized mutual information (NMI) and adjusted Rand index (ARI) for HTC and KMeans at \(K=16\). Both methods were evaluated on the same 20,000 held-out cells using the same representation. KMeans was fitted on the 80,000 training cells before assignment of the held-out cells. Points and whiskers give means and sample standard deviations across five encoder seeds. \textbf{c,d,} NMI and ARI for all 100,000 cells in a single fixed representation (encoder seed 43) at \(K=2,4,8,16,32,64\). Dashed lines mark the resolution used in a,b. For each \(K\), KMeans and BisectingKMeans are summarized across three initializations (mean and sample standard deviation). Each HTC point represents one assignment using the frozen nodes at that resolution. Some whiskers are smaller than the symbols. Higher NMI and ARI indicate closer agreement with the reference states.}\par

\par\addvspace{12pt}
\noindent\scplate{fig:updated_biology}{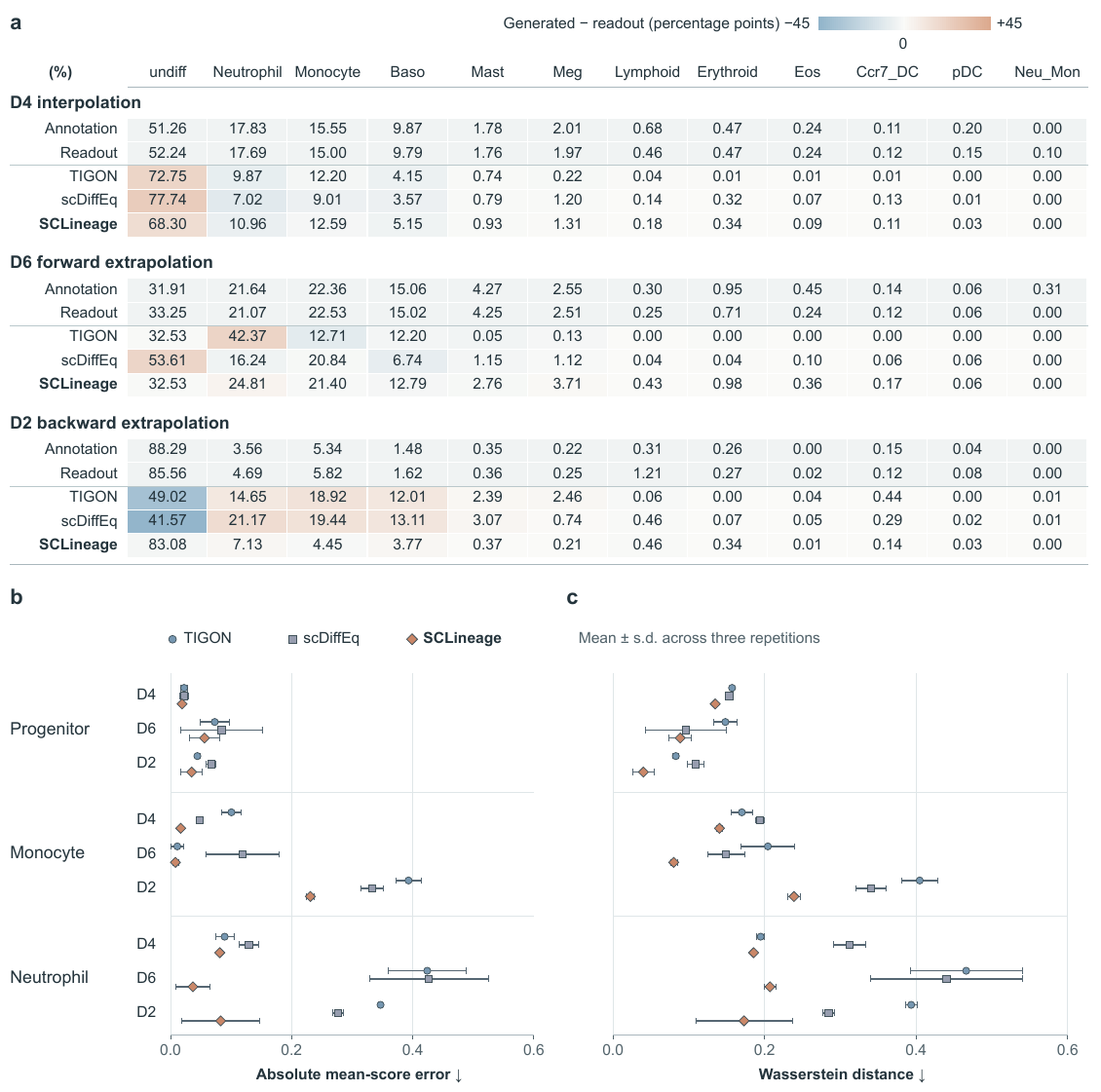}
  {Cell-type composition and marker-programme agreement in held-out LARRY populations.}
  {\textbf{a,} Cell-type composition for D4 interpolation, D6 forward extrapolation and D2 backward extrapolation. For each day, Annotation gives the observed percentages in the twelve cell classes, and Readout gives the percentages assigned to those same cells by the common readout. Each method row gives the mean generated percentages across three repetitions of 4,000 cells each. The colours show differences from the same-day Readout row on a shared scale from \(-45\) (blue) to \(+45\) (orange) percentage points. Columns are ordered by the mean readout proportion across the three days. Values rounded to 0.00 can include small nonzero proportions. \textbf{b,c,} Absolute error in mean programme score (b) and first-order Wasserstein distance between programme-score distributions (c) for each of the three predefined programmes. The common evaluation gene set excluded \textit{Ly6g}. Points and whiskers give means and sample standard deviations across three repetitions. Lower values indicate closer agreement. \path{source_data_additional.csv} provides the proportions, their standard deviations and the programme scores.}\par

\par\addvspace{12pt}
\noindent\scplate{fig:supp_ct34_benchmarks}{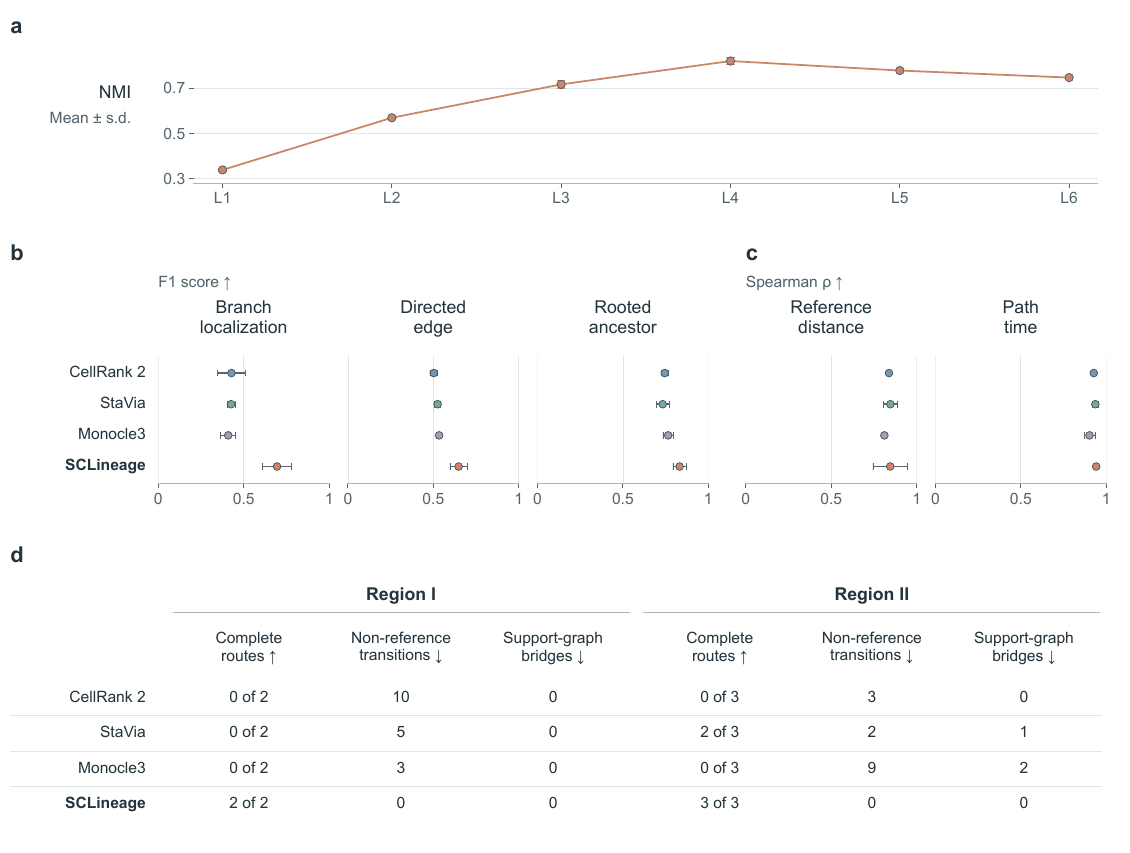}
  {Multiscale state organization and lineage recovery in CT34.}
  {\textbf{a,} Held-out normalized mutual information (NMI) across six HTC levels. Models were fitted on 80,000 cells and evaluated on 20,000 held-out cells. Points and whiskers show means and sample standard deviations across five training seeds. \textbf{b,c,} F1 scores for branch localization, directed edges and rooted ancestry (b), and Spearman correlations for reference distance and developmental time along graph routes (c). The five scores are shown on a common 0--1 display scale. Higher values indicate closer agreement with the reference. Each estimate summarizes five technical fits (mean and sample standard deviation). \textbf{d,} Route recovery for the local comparisons in Supplementary Fig.~\ref{fig:supp_fig3_routes_ancestry}a. The table gives the number of complete reference sequences recovered out of two paths in region I and three in region II. The remaining columns count distinct cell-to-cell edges that cross non-reference state transitions and support-graph bridges. Arrows indicate the favourable direction. \path{source_data_legacy.csv} provides the estimates and counts.}\par

\par\addvspace{12pt}
\noindent\scplate{fig:supp_clonal_benchmarks}{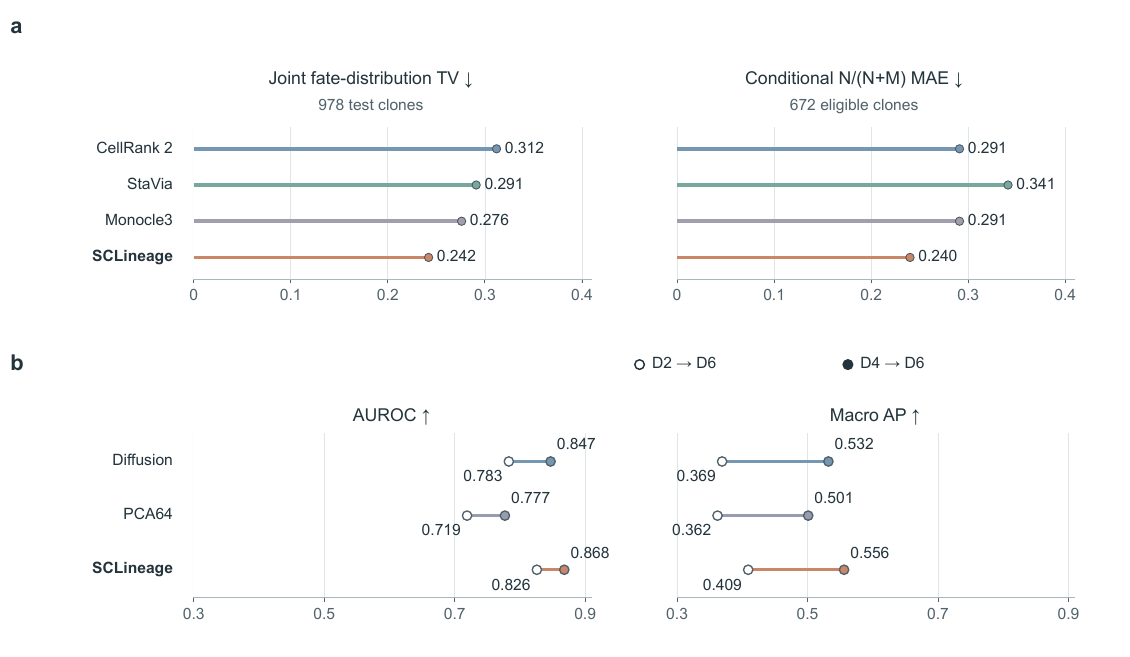}
  {Barcode-supported clonal fate inference with native and common readouts.}
  {\textbf{a,} Native D4-to-D6 fate estimates. Joint fate-distribution error is the mean total-variation distance (TV) across 978 test clones. Conditional neutrophil-bias error is the mean absolute error (MAE) in the neutrophil fraction among neutrophil and monocyte fates, N/(N+M), across 672 clones evaluable by all methods. Lower values indicate closer agreement with barcode-linked descendants. Supplementary Fig.~\ref{fig:supp_fig4_paired} gives paired confidence intervals for the baseline-minus-SCLineage differences in error. \textbf{b,} Ten-fate macro AUROC and macro average precision (AP) for Diffusion, PCA64 and SCLineage using the same day-ordered readout. For each representation and metric, a line connects the D2-to-D6 estimate (open circle) to the D4-to-D6 estimate (filled circle). Higher scores indicate better discrimination. \path{source_data_legacy.csv} provides the numerical estimates.}\par

\par\addvspace{12pt}
\noindent\scplate{fig:supp_generation_benchmarks}{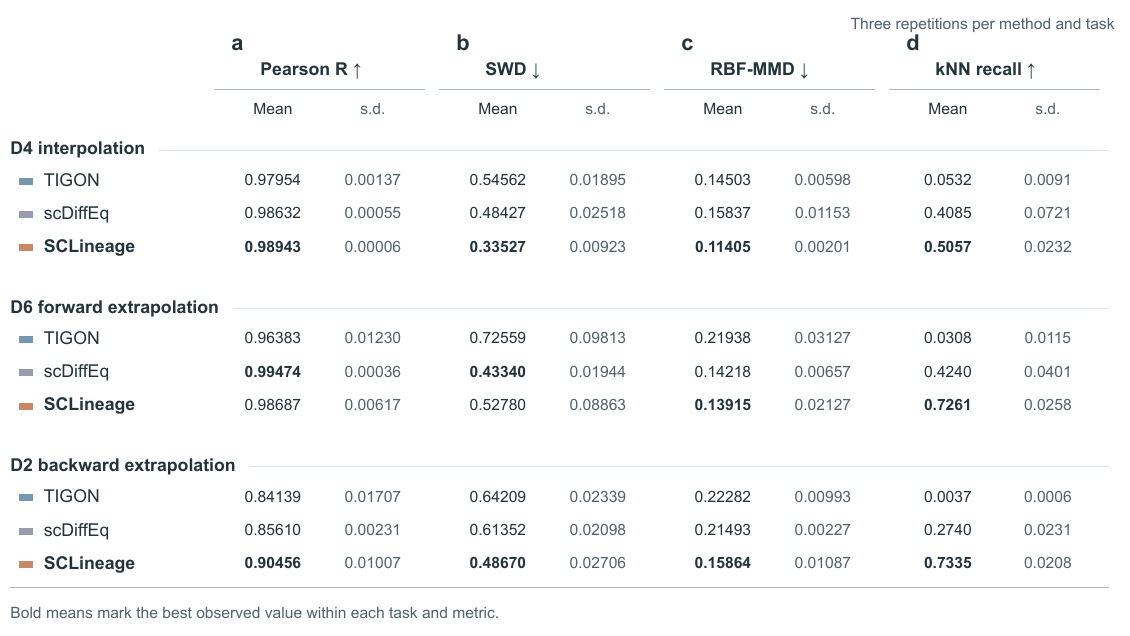}
  {Gene expression, distribution agreement and target coverage in held-out LARRY populations.}
  {\textbf{a--d,} Population-mean gene-expression Pearson \(R\) (a), sliced Wasserstein distance (SWD, b), RBF-MMD (c) and kNN recall (d) for TIGON, scDiffEq and SCLineage. Each method was evaluated on the same 14,962 D4, 29,569 D6 and 4,585 D2 cells, with the same 2,002 evaluation genes within a fold. For Pearson \(R\), SWD and RBF-MMD, entries give means and sample standard deviations across three model seeds (42--44) with 4,000 generated cells per fit. Recall is summarized across the three repetitions in Supplementary Fig.~\ref{fig:updated_quality}b and is expressed as a fraction here. Bold type marks the best mean for each task and metric. Arrows give the favourable direction. \path{source_data_legacy.csv} provides the values plotted in Fig.~\ref{fig:route_generation}f.}\par

\par\addvspace{12pt}
\noindent\scplate{fig:supp_path_ablation}{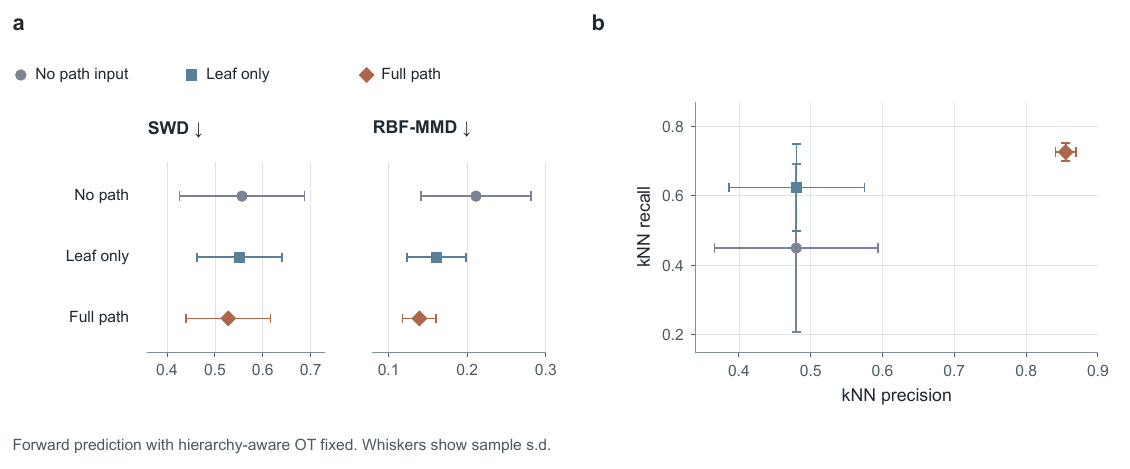}
  {Effect of path input during D6 forward prediction.}
  {The three D6 forward-prediction models differed in the input to the velocity network (no path, HTC leaf only or full hierarchical path). The hierarchy-aware optimal-transport coupling, its cost function and its path-cost weight were fixed. \textbf{a,} Sliced Wasserstein distance (SWD) and Gaussian-kernel maximum mean discrepancy (RBF-MMD) between generated and observed populations. Lower distances indicate closer agreement. \textbf{b,} Each symbol gives the mean kNN precision (horizontal axis) and recall (vertical axis) for one input condition. For each input condition, we averaged each metric over five cell resamples within each of three repetitions. Symbols show the means across repetitions and whiskers show one sample standard deviation. The full-path values also appear in Supplementary Fig.~\ref{fig:updated_quality}a,b. The distance metrics in panel a summarize three training seeds (42--44), with 4,000 cells generated per fit. \path{source_data_legacy.csv} provides the numerical summaries.}\par

\par\addvspace{12pt}
\noindent\scplate{fig:supp_generation_extensions}{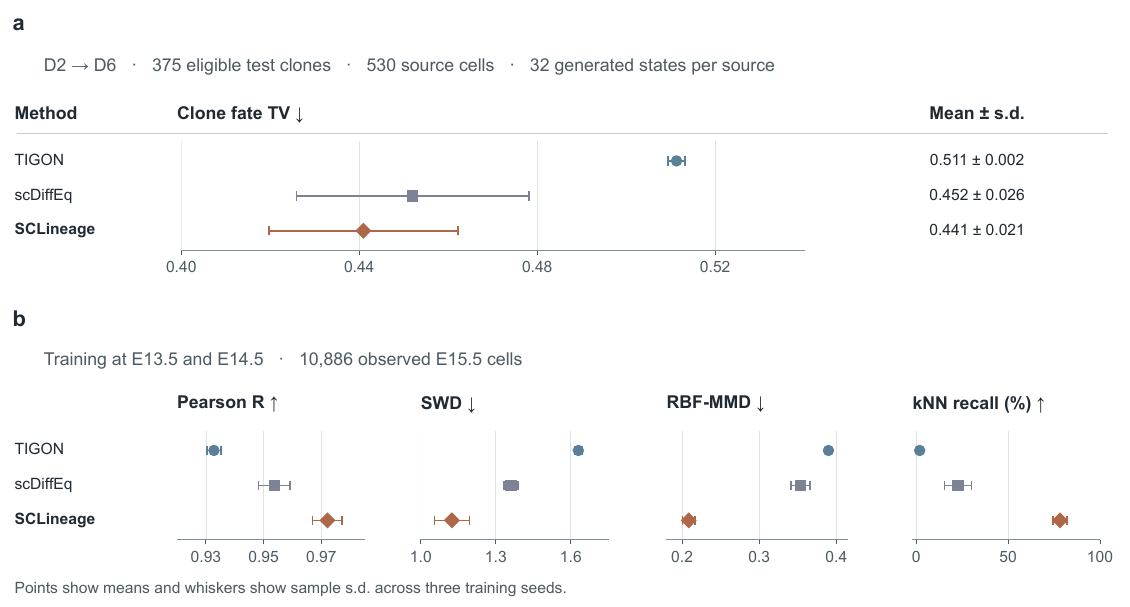}
  {Clonal fidelity in LARRY and population prediction in the developing pancreas.}
  {\textbf{a,} Total-variation distance (TV) between predicted and observed D6 fate distributions in 375 LARRY test clones. For each model and seed, 32 states were generated for each of the same 530 D2 source cells. Lower TV indicates closer agreement with barcode-linked descendant fates. \textbf{b,} Prediction of the pancreatic E15.5 population from E13.5 and E14.5 cells. Pearson \(R\) compares population means across 2,000 training-selected genes, using 4,000 generated cells per method and seed and all 10,886 observed E15.5 cells. Sliced Wasserstein distance (SWD), Gaussian-kernel maximum mean discrepancy (RBF-MMD) and kNN recall were averaged over five resamples of 500 generated and 500 observed cells per seed. Recall is given as a percentage. In both panels, points and whiskers show means and sample standard deviations across three model seeds (42--44). Arrows indicate the favourable direction. Numerical summaries are provided in \path{source_data_legacy.csv}.}\par

\par\addvspace{12pt}
\noindent\scplate{fig:otcfm_matched_population}{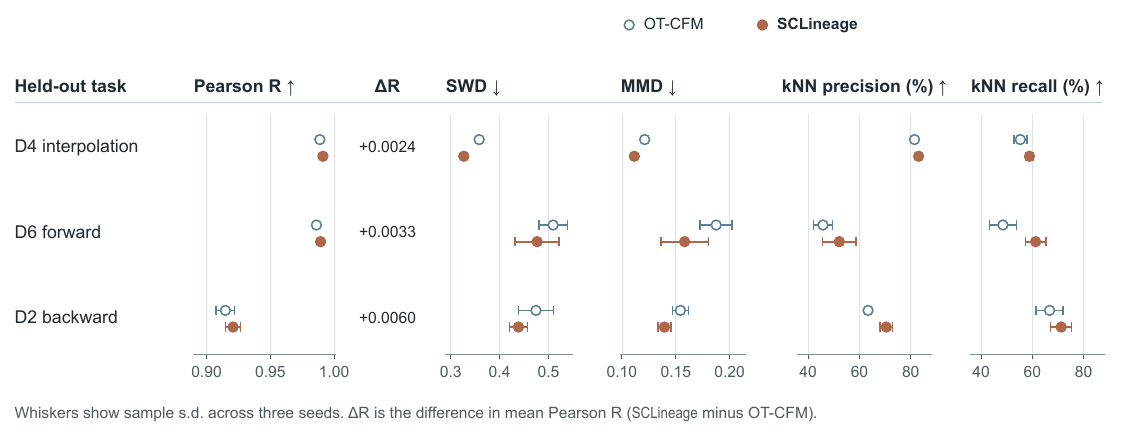}
  {Matched-population prediction with OT-CFM and SCLineage.}
  {Each row compares the two methods on the same held-out day. The OT-CFM baseline paired training cells by expression distance and supplied zero path embeddings to its velocity network. The five plots compare OT-CFM (open blue points) with SCLineage (filled terracotta points) on population-mean gene-expression Pearson \(R\), sliced Wasserstein distance (SWD), maximum mean discrepancy (MMD), kNN precision and kNN recall. Whiskers show sample standard deviations across three model seeds. The \(\Delta R\) column gives the difference in mean Pearson \(R\) (SCLineage minus OT-CFM). Precision and recall are percentages, with standard deviations in percentage points. Each metric uses the same scale across the three tasks. Arrows indicate the favourable direction. \path{source_data_otcfm_matched_population.csv} provides the numerical results.}\par

\newlength{\sclHeadWidth}
\newcommand{\sclPanel}[2]{%
  \par\addvspace{\sclPanelSep}\noindent
  \hangindent=1.52em\hangafter=1%
  \makebox[1.52em][l]{\sffamily\bfseries #1,}#2\par}
\newcommand{\sclPlateStart}[4]{%
  \clearpage\begingroup
  \setlength{\parindent}{0pt}\setlength{\parskip}{0pt}%
  \setlength{\emergencystretch}{1.2em}%
  \refstepcounter{figure}\label{#1}%
  \noindent\includegraphics[width=\linewidth]{#2}\par
  \vspace{\sclFigGap}%
  {\normalfont\fontsize{9.7}{12.2}\selectfont\bfseries\raggedright
    \settowidth{\sclHeadWidth}{\figurename~\thefigure\enspace\textbar\enspace}%
    \hangindent=\sclHeadWidth\hangafter=1\relax
    \figurename~\thefigure\enspace\textbar\enspace #3\par}%
  \vspace{\sclTitleGap}%
  \normalfont\sclTextSize\selectfont
  #4\par}
\newcommand{\sclClose}[2]{%
  \par\addvspace{\sclBandSep}\nointerlineskip
  {\color[gray]{0.73}\hrule height 0.4pt}\nobreak
  \vspace{\sclBandSep}\noindent
  \textbf{#1}\enspace #2\par
  \endgroup}

\def\sclTextSize{\fontsize{9.65}{13}}
\def\sclFigGap{12pt}
\def\sclTitleGap{6pt}
\def\sclPanelSep{5pt}
\def\sclBandSep{10pt}
\sclPlateStart{fig:branch_switching}{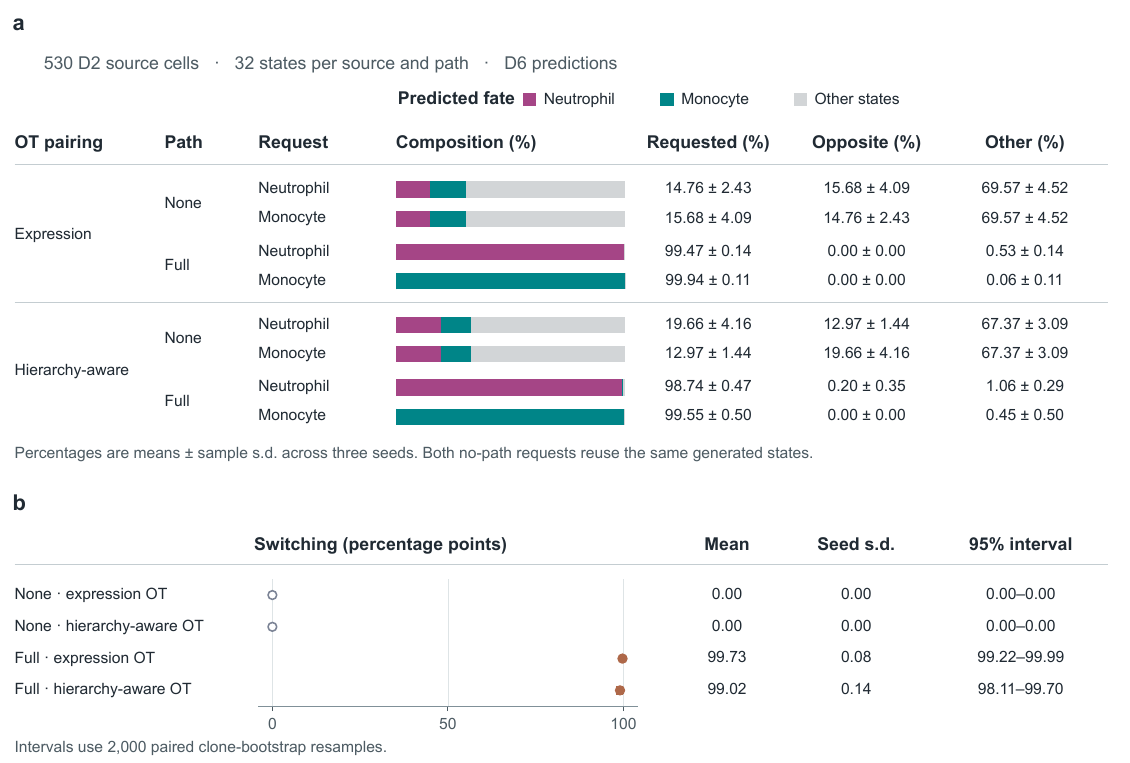}
{Predicted fates of the same source cells \mbox{under paired path requests}.}
{Four model variants combine two velocity-network inputs (no path or full path) with two optimal-transport (OT) coupling rules (expression-only or hierarchy-aware). Paired neutrophil and monocyte requests used the same 530 D2 source cells, initial noise and D6 prediction day, with 32 states per source cell and requested path. For each seed, D4 cell-state annotations determined the full HTC path used for each requested fate.}
\sclPanel{a}{A fixed classifier trained on D2 and D4 expression and cell-state annotations assigned each generated state to its most probable class. Bars show the resulting neutrophil, monocyte and other-fate proportions. The numerical columns report the percentages assigned to the requested branch, the opposite branch and other states (mean across three seeds \(\pm\) sample standard deviation in percentage points). The two requests in each no-path condition use the same generated states.}
\sclPanel{b}{Mean paired switching effect in percentage points, with 95\% intervals from 2,000 paired clone-bootstrap resamples. The adjacent columns list the point estimate, the sample standard deviation across seeds and the bootstrap interval bounds. Zero denotes no response to the requested branch, and values near 100 indicate near-complete switching. The full SCLineage model uses full-path input and hierarchy-aware OT.}
\par\addvspace{5pt}{\fontsize{8.55}{11.4}\selectfont \path{source_data_branch_switching.csv} and \path{source_data_branch_switching_paired.csv} provide the numerical results.\par}
\sclClose{Source data.}{\path{source_data_legacy.csv} and \path{source_data_additional.csv} provide numerical results for Supplementary Figs.~\ref{fig:supp_fig4_paired} and \ref{fig:updated_quality}--\ref{fig:supp_generation_extensions}, including sample SDs, confidence-interval bounds and repetition-level estimates where available. Tables~\ref{tab:information_isolation}--\ref{tab:key_generation_settings} document the experimental design and model settings. Aggregate results for Fig.~\ref{fig:path_interventions}, including the separate blood and pancreas comparisons, are provided in \mbox{\path{source_data_path_requests.csv}}.}

\clearpage
\endgroup

\end{document}